\pdfoutput=1
\documentclass[11pt,a4paper]{article}
\usepackage[T1]{fontenc}
\usepackage[utf8]{inputenc}
\usepackage{lmodern}
\usepackage[margin=24mm]{geometry}
\usepackage{amsmath,amssymb,bm}
\usepackage{graphicx}
\usepackage{booktabs}
\usepackage{microtype}
\usepackage[section]{placeins}
\usepackage[numbers,sort&compress]{natbib}
\usepackage[hidelinks]{hyperref}
\graphicspath{{figures/}}
\newcommand{\dd}{\mathrm{d}}
\newcommand{\Rey}{\mathrm{Re}}
\newcommand{\trg}{\operatorname{tr}_{g}}
\newcommand{\Pb}{\mathcal P_b}
\newcommand{\Ps}{\mathcal P_s}
\newcommand{\doi}[1]{\href{https://doi.org/#1}{doi:~\nolinkurl{#1}}}
\title{Curvilinear Lattice Boltzmann Method on Uniform and Wall-Clustered Grids for Transitional Flows}
\author{%
\begin{minipage}{\dimexpr\textwidth-2\tabcolsep\relax}\centering
\normalsize
Maher Sawaf\textsuperscript{a,*}, Jonas Latt\textsuperscript{b},
Nikolaus A. Adams\textsuperscript{c}, Mostafa S. Shadloo\textsuperscript{a,d}
\\[1em]
\small\itshape
\textsuperscript{a}INSA Rouen Normandie, Univ Rouen Normandie, CNRS,
Normandie Univ, CORIA UMR 6614, Rouen, 76000, France\\[0.3em]
\textsuperscript{b}Department of Computer Science, University of Geneva,
Geneva, 1211, Switzerland\\[0.3em]
\textsuperscript{c}Chair of Aerodynamics and Fluid Mechanics,
Technical University of Munich, Boltzmannstr.~15, Garching, 85748, Germany\\[0.3em]
\textsuperscript{d}Institut Universitaire de France, Rue Descartes,
Paris, 75231, France\\[0.8em]
\normalfont\footnotesize
\textsuperscript{*}Corresponding author:
\href{mailto:maher.sawaf@insa-rouen.fr}{maher.sawaf@insa-rouen.fr}
\end{minipage}}
\date{}
\begin{document}
\maketitle

\begin{abstract}
We extend a previously developed exact-streaming, metric-Gaussian curvilinear lattice Boltzmann method to smoothly wall-clustered grids and study three-dimensional Taylor--Couette transition on uniform and stretched body-fitted lattices. While preserving interpolation-free streaming on the computational lattice through local metrics and Christoffel connection sources, the stretched formulation introduces a two-rate hybrid stress correction that separates the metric-isotropic and metric-deviatoric components of the diagonal third-moment defect with zero net normal flux across impermeable walls. The method is evaluated against a high-order direct numerical simulation reference and Cartesian curved-wall closures. The uniform body-fitted solver closely matches the high-order reference, achieves lower errors than the tested Cartesian closures at matched resolution, and conserves mass without restoration, while wall clustering preserves the transitional evolution and illustrates the balance between wall and core resolution. A complementary frozen-base eigenvalue analysis identifies localized inner-wall numerical modes, showing that grid stretching and bulk relaxation must be chosen jointly rather than relying on the stress correction alone for stability.
\end{abstract}

\section{Introduction}
\label{sec:intro}

Simulating three-dimensional transitional and turbulent wall-bounded flows on curved geometries with the lattice Boltzmann method (LBM) requires accurately representing both curved surfaces and steep near-wall shear layers while retaining the parallel efficiency of local collide-and-stream advection. On a regular Cartesian lattice, curved boundaries generally intersect lattice links and require boundary reconstruction such as the Filippova--H\"anel~\cite{filippova1998} and Mei--Luo--Shyy~\cite{mei1999} closures, whose accuracy and mass conservation depend on the linkwise closure and its implementation. Body-fitted grids align the computational boundary with the physical surface, eliminating link-cut wall reconstruction, and smooth wall-normal clustering further concentrates resolution where wall shear gradients are steepest. Extending exact-streaming curvilinear LBM to smoothly stretched, wall-clustered grids, however, introduces coupled demands on viscous stress consistency, numerical wall-mode stability, and the balance between wall and interior resolution.

Several families of methods have been developed to handle nonuniform and body-fitted grids in LBM. Interpolation-based schemes on nonuniform lattices~\cite{he1996}, finite-difference discretizations in curvilinear coordinates~\cite{meishyy1998}, multi-domain grid refinement with interface reconstruction and filtering~\cite{lagrava2012}, and semi-Lagrangian body-fitted transport for wall-bounded turbulence~\cite{diilio2018} provide geometric flexibility at the cost of modifying the exact streaming step. Recent interpolation-based DNS of turbulent channel and duct flows on nonuniform meshes by Jin et al.~\cite{jin2025} similarly showed that near-wall clustering must be evaluated alongside the interpolation order of the transport operator. An alternative route formulates the kinetic equation directly in computational coordinates so that streaming remains a one-to-one permutation on a regular lattice. Chen's volumetric curvilinear formulation~\cite{chen1998,chen2021} and its assessment on solvable flows by Chekhlov et al.~\cite{chekhlov2023} established that interpolation-free advection still requires careful recovery of hydrodynamic moments and boundary consistency on deformed grids. More recently, Yahia, Premnath and Schupbach~\cite{yahia2026} developed D2Q9 orthogonal-coordinate schemes with collide-and-stream transport on smoothly clustered grids using metric-dependent equilibria, geometric forcing, and normal-stress gradient corrections.

The present work builds on the three-dimensional metric-Gaussian D3Q27 cumulant formulation~\cite{sawafsubmitted}, which embeds physical geometry through a metric-dependent Gaussian equilibrium and Christoffel connection sources while subtracting a homogeneous reference state during streaming to keep advection exact and interpolation-free. Although the geometric core accommodates general nonorthogonal mappings, the annular domains considered here are orthogonal. Extending this framework from uniform curvilinear grids to smoothly wall-clustered three-dimensional lattices requires addressing two methodological issues that form the core contributions of this paper.

First, nonuniform radial spacing amplifies the diagonal third-moment defect inherent to the discrete D3Q27 velocity set, which can contaminate the recovered viscous stress if left uncorrected. Saadat, Dorschner and Karlin~\cite{saadat2021} addressed this defect on rectangular stretched grids via an extended equilibrium. On a smoothly stretched curvilinear grid with a cumulant collision operator, however, isotropic (volumetric) and deviatoric (shear) stresses relax at distinct rates~\cite{geier2015}, so a stress correction must respect the local metric decomposition and remain compatible with impermeable curved walls. We therefore formulate a two-rate hybrid correction that splits the conservative transport divergence of the diagonal third-moment defect into metric-isotropic and metric-deviatoric parts: the isotropic part enters the raw second-moment source term, while the deviatoric part shifts the collision target through the shear relaxation time, using a discrete radial flux stencil with zero net normal defect flux through the walls.

Second, viscous stress consistency alone does not guarantee numerical stability when grid stretching varies continuously toward a moving curved wall. To determine which combinations of stretching amplitude $a$ and bulk relaxation time $\tau_b$ remain linearly damped, we carry out a frozen-base eigenvalue modal analysis of the complete discrete time step across the $(a,\tau_b)$ plane. The spectrum identifies near-grid-scale numerical modes localized at the moving inner cylinder and maps a clear stability boundary showing that stretching and bulk relaxation interact non-monotonically and must be chosen jointly.

To assess both accuracy and numerical behavior in a demanding three-dimensional setting, we simulate transitional Taylor--Couette flow at $\Rey=4000$ following the high-order benchmark of Wang and Jourdan~\cite{wang2021}. Taylor--Couette transition combines curved moving and stationary walls, centrifugal instability, and thin shear layers with sharp enstrophy landmarks (a first maximum, an intervening minimum, and a second maximum) that are far more sensitive to spatial resolution than global kinetic energy. This configuration also exposes an important resolution trade-off for wall clustering: unlike an external boundary layer with a passive free stream, the annular gap interior is filled with developing vortices and shear layers that carry a substantial fraction of the global enstrophy. Concentrating radial nodes near the walls at a fixed node count necessarily coarsens the core, making Taylor--Couette transition a stringent test of whether smooth wall clustering preserves the accuracy of the curvilinear solver.

To keep the parameter variations transparent, the numerical study is organized into three clear sets of simulations. First, four production curvilinear runs span two three-dimensional resolutions ($N_r=108$ and $N_r=148$ radial fluid nodes, with azimuthal and axial counts scaled proportionally): two uniform runs without defect correction ($\mathrm{U}_{\mathrm{NC}}^{108,148}$ at $a=0$, $\tau_b=0.6$) and two wall-clustered runs with the hybrid correction ($\mathrm{S}_{\mathrm{H}}^{108,148}$ at $a=0.33$, $\tau_b=1$). Second, two auxiliary uniform-hybrid runs ($\mathrm{U}_{\mathrm{H}}^{108,148}$ at $a=0$, $\tau_b=1$) probe the unstable region of the $(a,\tau_b)$ modal map with the hybrid correction active, separating the role of the stress correction from the role of the $(a,\tau_b)$ operating point. Third, two targeted sensitivity checks at $N_r=108$ assess the bulk-viscosity ratio and the evaluation point of the moving-wall increment, followed by an independent four-resolution comparison ($N=48, 72, 108, 148$) contrasting the uniform body-fitted formulation with Cartesian curved-wall LBM closures.

\section{Methodology}\label{sec:method}

The calculations use the metric-Gaussian curvilinear formulation with a cumulant collision operator, whose governing kinetic construction is detailed in Ref.~\cite{sawafsubmitted}. The subsections below specify the Taylor--Couette setup, mapped lattice, wall update, two-rate hybrid stress correction, linearized wall-mode analysis, and comparison diagnostics.

\subsection{Flow configuration and initial data}\label{sec:setup}
The annulus has inner and outer radii $r_i$ and $r_o$, gap $d=r_o-r_i$, and axial length $L$. The inner cylinder rotates with tangential speed $U_w$ and the outer cylinder is stationary. The governing parameters are
\begin{equation}
 \eta=\frac{r_i}{r_o}=\frac12,\qquad \frac{L}{d}=2\pi,\qquad
 \Rey=\frac{U_wd}{\nu}=4000,\qquad
 \mathrm{Ma}=\frac{U_w}{c_s}=0.1,\qquad \hat t=\frac{tU_w}{d}.
 \label{eq:parameters}
\end{equation}

The full azimuthal domain and the axial direction are periodic, and both cylindrical walls are impermeable and no-slip. Transition is triggered by the initial perturbation prescribed in Ref.~\cite{wang2021}. Writing $\omega_i=U_w/r_i$ and $\psi=\pi(r-r_i)/r_i$,
\begin{align}
 A&=-\frac{\omega_i\eta^2}{1-\eta^2},& B&=\frac{\omega_i r_i^2}{1-\eta^2},\nonumber\\
 u_\theta&=Ar+B/r+\epsilon U_w\sin\theta\sin\psi\sin(z/d),&
 u_r&=\epsilon U_w\cos\theta\sin\psi\sin(z/d),\qquad u_z=0,
 \label{eq:initial_velocity}
\end{align}
with $\epsilon=0.1$. The initial pressure variation is specified as
\begin{equation}
 p_* =\rho_0\left[\frac{A^2r^2}{2}+2AB\log(r/r_i)-\frac{B^2}{2r^2}\right]
 +\frac{\rho_0(\epsilon U_w)^2}{2}\cos(2\theta)\sin(2\psi)\sin(2z/d).
 \label{eq:initial_pressure}
\end{equation}
Using Eq.~\eqref{eq:initial_pressure}, the isothermal LBM density is initialized as $\rho=\rho_0+(p_*-\langle p_*\rangle_V)/c_s^2$, which preserves mean density and the prescribed pressure variation. This differs at low-Mach order from the constant-density, variable-temperature initialization of the compressible reference calculation~\cite{wang2021}, contributing a small baseline offset distinct from spatial discretization error.

\subsection{Mapped lattice and metric}\label{sec:map}
Let $\bm q=(q^\theta,q^r,q^z)$ denote unit-spaced computational coordinates and set $\xi=q^r/N_r$. Fluid centers lie at $q^r=j+1/2$, $j=0,\ldots,N_r-1$. The radial, azimuthal, and axial mapping is
\begin{equation}
 r=r_i+d\left[\xi-\frac{a}{2\pi}\sin(2\pi\xi)\right],\qquad
 \theta=\Delta\theta q^\theta,\quad z=h_zq^z,\quad
 \Delta\theta=\frac{2\pi}{N_\theta},\quad h_z=\frac{L}{N_z}.
 \label{eq:map}
\end{equation}
Here $a=0$ gives a uniform radial grid and $a=0.33$ clusters nodes smoothly toward both walls. With $h_r=\dd r/\dd q^r$ and $h_\theta=r\Delta\theta$,
\begin{equation}
 h_r=\frac d{N_r}[1-a\cos(2\pi\xi)],\qquad
 g_{ij}=\operatorname{diag}(h_\theta^2,h_r^2,h_z^2),\quad
 g^{ij}=(g^{-1})_{ij},\quad J=\sqrt{\det g}=h_\theta h_rh_z.
 \label{eq:metric}
\end{equation}
The nonzero Christoffel connection coefficients are
\begin{equation}
 \Gamma^\theta_{\theta r}=\Gamma^\theta_{r\theta}=\frac{h_r}{r},\qquad
 \Gamma^r_{\theta\theta}=-\frac{r\Delta\theta^2}{h_r},\qquad
 \Gamma^r_{rr}=\frac{\dd^2r/\dd(q^r)^2}{h_r},
 \label{eq:connection}
\end{equation}
where superscripts label computational components. In particular, the radial connection $\Gamma^r_{rr}$ introduced by stretching is retained explicitly.

\begin{figure}[htbp]
\centering
\includegraphics[width=.88\linewidth]{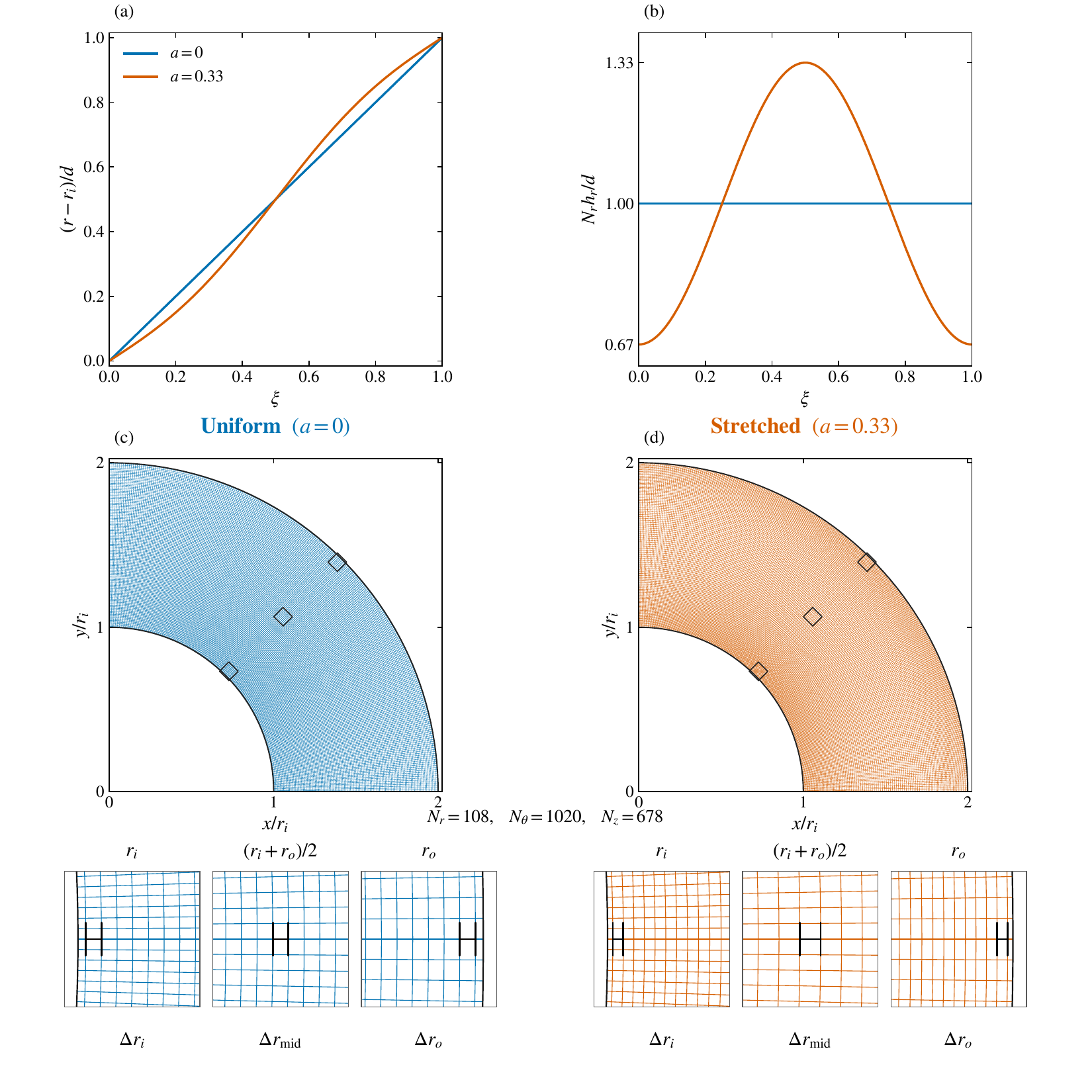}
\caption{Mapped annulus: (a) radial coordinate; (b) normalized radial metric; (c,d) uniform ($a=0$) and wall-clustered ($a=0.33$) quarter-annulus lattices at $N_r=108$, $N_\theta=1020$. All 108 radial centers and every azimuthal lattice position in the quarter domain are shown. Insets display identical physical windows of width $0.105r_i$ near the inner wall, mid-gap, and outer wall, centered at $\theta=\pi/4$. Coordinates are normalized by $r_i$. The full three-dimensional annulus is simulated with $N_z=678$.}
\label{fig:domain}
\end{figure}

At fixed $d$ and $N_r$, the wall and mid-gap spacings in Eq.~\eqref{eq:metric} approach $(1-a)d/N_r$ and $(1+a)d/N_r$. For $a=0.33$, wall spacing is reduced by $33\%$ and core spacing is increased by $33\%$, giving a maximum-to-minimum spacing ratio of approximately $1.985$ (Fig.~\ref{fig:domain}). The solvers use lattice-unit gap scales $d_{\rm lu}=N_r$ on the uniform grid and $d_{\rm lu}=N_r/(1-a)$ on the stretched grid, keeping $h_r=1$ at the wall faces in the stretched gauge. Consequently, equal node counts correspond to different lattice-unit viscosities and time-step increments in $\hat t$.

\subsection{Geometric kinetic core and wall update}\label{sec:core}
The geometric kinetic formulation is detailed in Ref.~\cite{sawafsubmitted}; only the ingredients required for the present extension are summarized here. On the D3Q27 velocity set $\bm c_\alpha\in\{-1,0,1\}^3$ with $c_s^2=1/3$, the local Gaussian equilibrium has contravariant mean velocity $U^i$ and covariance $c_s^2g^{ij}$, satisfying
\begin{equation}
 \sum_\alpha f_\alpha^{\rm eq}=\rho,\quad
 \sum_\alpha c_\alpha^if_\alpha^{\rm eq}=\rho U^i,\quad
 \Pi_{\rm eq}^{ij}=\rho U^iU^j+\rho c_s^2g^{ij}.
 \label{eq:gaussian}
\end{equation}
The D3Q27 equilibrium reproduces all representable tensor-product moments of the continuous Gaussian, while the diagonal third moment exhibits a discrete defect treated in Section~\ref{sec:hybrid}.

The evolved volumetric populations are $\bar N_\alpha=J(f_\alpha-R_\alpha/2)$, where $R_\alpha$ is the source term in population space with zero zeroth moment ($R_{000}=0$) and unit lattice time step. Denoting the local cumulant collision by $f^{\rm post}=\mathcal C(f)$, the update consists of local collision/forcing followed by exact perturbation streaming:
\begin{align}
 f_\alpha&=\bar N_\alpha/J+R_\alpha/2,\qquad
 \bar f_\alpha^*=\bar N_\alpha/J+(f_\alpha^{\rm post}-f_\alpha)+R_\alpha,
 \label{eq:collision}\\
 \delta_\alpha^*&=J(\bar f_\alpha^*-f_{\alpha,\rm ref}),\nonumber\\
 \bar N_\alpha^{n+1}(\bm q)&=J(\bm q)f_{\alpha,\rm ref}(\bm q)
 +\delta_\alpha^*(\bm q-\bm c_\alpha).
 \label{eq:stream}
\end{align}

The static-grid implementation uses a rest reference with $U^i_{\rm ref}=0$ and global mean density $\rho_{\rm ref}=\sum_{\bm q,\alpha}\bar N_\alpha/\sum_{\bm q}J$. Gaussian connection moments are reference-subtracted, and the nonequilibrium viscous connection is included. Velocity recovery uses four fixed-point half-source iterations per step: each iteration reconstructs physical populations from the previous source, evaluates the updated source, and updates the velocity, with the final collision shift recomputed at the updated velocity and the full source retained from the fourth iteration. All higher-order cumulant relaxation rates are set to unity. Equation~\eqref{eq:stream} transports only the reference-subtracted perturbation $\delta_\alpha^*$ through an exact lattice shift without spatial interpolation.

At each cylindrical wall, an incoming lattice direction $\alpha$ is paired with its opposite outgoing direction $\bar\alpha$:
\begin{equation}
 \bar N_\alpha^{n+1}=J f_{\alpha,\rm ref}+\delta_{\bar\alpha}^*
 +J\left[f_\alpha^{\rm eq}(\rho_{\rm ref},\bm U_w,g^{-1})
             -f_{\bar\alpha}^{\rm eq}(\rho_{\rm ref},\bm U_w,g^{-1})\right].
 \label{eq:wall}
\end{equation}
The odd-equilibrium increment vanishes at the stationary outer wall. At the moving inner wall, the tangential contravariant velocity is $U_w^\theta=U_w/h_\theta$, with $h_\theta$, $g^{-1}$, and $J$ evaluated at the adjacent fluid cell (sensitivity to evaluating these factors at the physical wall surface is checked in Section~\ref{sec:sensitivity} and Appendix~\ref{app:wall_evaluation}). Both walls lie halfway between computational nodes, with their physical radii prescribed by Eq.~\eqref{eq:map}.

Because the rest reference is even in velocity and the tangential odd-equilibrium increment sums to zero over the incoming link set on the orthogonal annulus, Eq.~\eqref{eq:wall} is strictly mass-neutral in exact arithmetic alongside mass-conserving collision and $R_{000}=0$ (Appendix~\ref{app:mass}). No mass-restoration step is required. Since momentum is exchanged with the moving and stationary walls, momentum consistency is assessed through wall torque diagnostics rather than constant fluid momentum.

\subsection{Hybrid correction and two-rate stress treatment}\label{sec:hybrid}
For any symmetric contravariant tensor $X^{ij}$, define the three-dimensional metric-isotropic and metric-deviatoric projection operators
\begin{equation}
 \trg X=g_{ij}X^{ij},\qquad
 (\Pb X)^{ij}=\frac{\trg X}{3}g^{ij},\qquad
 \Ps X=X-\Pb X,
 \label{eq:projectors}
\end{equation}
which satisfy $\Pb\Ps=0$, $\Pb^2=\Pb$, and $\Ps^2=\Ps$ by virtue of $g_{ij}g^{ij}=3$.

Let $\tau_s=1/\omega_s$ and $\tau_b=1/\omega_b$ denote the shear and bulk-channel relaxation times. In the standard Newtonian stress convention, the shear viscosity $\nu$ and kinematic bulk viscosity $\nu_b$ are
\begin{equation}
 \nu=c_s^2(\tau_s-1/2),\qquad
 \nu_b=\frac23c_s^2(\tau_b-1/2),\qquad
 \bm\sigma_{\rm visc}=2\rho\nu\bm S_{\rm dev}
                 +\rho\nu_b(\nabla\!\cdot\bm u)\bm I.
 \label{eq:viscosities}
\end{equation}
The shear relaxation time $\tau_s$ is determined by $\Rey$ and $\mathrm{Ma}$ in Eq.~\eqref{eq:parameters}, while the bulk relaxation time $\tau_b$ is set independently to $0.6$ or $1$ in the production and auxiliary runs.

Because $(c_\alpha^i)^3=c_\alpha^i$ on D3Q27, the diagonal third-moment defect relative to the Gaussian target is
\begin{equation}
 E^i=Q_{\rm disc}^{iii}-Q_G^{iii}
 =\rho\left[(1-3c_s^2g^{ii})U^i-(U^i)^3\right],\qquad
 \Delta E^i=E^i-E^i_{\rm ref},
 \label{eq:defect}
\end{equation}
with no summation over $i$. On stretched grids where $3c_s^2 g^{ii}=g^{ii}$ departs appreciably from unity, this defect scales linearly with $U^i$ and directly affects the viscous stress. We form its conservative transport divergence in computational coordinates,
\begin{equation}
 D_T^{ij}=\delta_{ij}^{K}\frac1J\partial_{q^i}(J\Delta E^i)
 \quad\text{(no sum over the free indices)},
 \label{eq:transport_defect}
\end{equation}
where $\delta_{ij}^{K}$ selects diagonal components. Azimuthal and axial derivatives use centered differences. For the radial flux $F_j=J_j\Delta E_j^r$, the discrete divergence is constructed in conservative face-flux form with zero wall flux:
\begin{equation}
 F_{j+1/2}=\frac{F_j+F_{j+1}}2,\qquad
 F_{-1/2}=F_{N_r-1/2}=0,\qquad
 (D_T^{rr})_j=\frac{F_{j+1/2}-F_{j-1/2}}{J_j}.
 \label{eq:wall_flux}
\end{equation}
By telescoping summation, Eq.~\eqref{eq:wall_flux} satisfies $\sum_j J_j(D_T^{rr})_j=0$, ensuring zero net radial defect flux through the impermeable walls.

To treat the isotropic and deviatoric channels consistently with their distinct relaxation rates, the hybrid correction splits $D_T$ via Eq.~\eqref{eq:projectors}:
\begin{equation}
 R_D^{ij}=(\Pb D_T)^{ij},\qquad
 C_s^{ij}=\chi_s(\Ps D_T)^{ij},\qquad \chi_s=\tau_s-\tfrac12.
 \label{eq:hybrid}
\end{equation}
Here $R_D$ is added to the six raw second source moments, whereas $C_s$ shifts the second-order collision target. Neither term alters density or momentum. Defining $\chi_b=\tau_b-1/2$ and $\mathcal H=\chi_s\Ps+\chi_b\Pb$, the targeted Chapman--Enskog defect residual cancels identically without fitted parameters:
\begin{equation}
 \mathcal H(D_T-R_D)-C_s
 =\chi_s\Ps D_T-\chi_s\Ps D_T=0.
 \label{eq:cecancel}
\end{equation}
Equation~\eqref{eq:cecancel} enforces consistency of the targeted viscous-stress defect using only the shear and bulk relaxation times already present in collision; it does not guarantee numerical stability, which is examined separately in Section~\ref{sec:modal}.

Note that Appendix~A.6 of Ref.~\cite{sawafsubmitted} wrote the full covariant defect divergence,
\begin{equation}
 D_{\rm cov}^{ij}=D_T^{ij}+\Gamma^i_{jj}\Delta E^j+\Gamma^j_{ii}\Delta E^i,
 \label{eq:covariant_defect}
\end{equation}
with no summation over the free indices. Here the extra connection contractions in Eq.~\eqref{eq:covariant_defect} are excluded while the Gaussian connection source is retained separately, so the hybrid correction is defined specifically by Eqs.~\eqref{eq:transport_defect}--\eqref{eq:hybrid}.

The same two-rate split enters the nonequilibrium viscous connection. With $\Pi_{\rm neq}$ measured relative to the unshifted Gaussian target in Eq.~\eqref{eq:gaussian},
\begin{equation}
 \Sigma^{ij}=(1-\omega_s/2)(\Ps\Pi_{\rm neq})^{ij}
 +(1-\omega_b/2)(\Pb\Pi_{\rm neq})^{ij}+\frac{\omega_s}{2}C_s^{ij},
 \qquad R_{\rm visc}^i=-\Gamma^i_{jk}\Sigma^{jk}.
 \label{eq:stress_source}
\end{equation}
Likewise, first-order Chapman--Enskog initialization prescribes the physical orthonormal kinetic stress as
\begin{equation}
 \Pi_{{\rm neq},0}^{ab}=-2\rho c_s^2
       (\tau_s S_{\rm dev}^{ab}+\tau_b S_{\rm iso}^{ab}),
 \label{eq:ceinit}
\end{equation}
followed by transformation to computational components. When the hybrid correction is active, an additional $-\Ps D_T/2$ is included in $\Pi_{{\rm neq},0}$ so that, via $1-\omega_s/2=\omega_s\chi_s$, the time-centered contribution of $C_s$ cancels in Eq.~\eqref{eq:stress_source} at $t=0$. In the uniform solver, initial populations are projected onto the wall manifold, whereas in the stretched solver this initialization projection is disabled and the wall rule is applied during streaming only.

\subsection{Frozen-base wall-mode analysis}\label{sec:modal}
Because grid stretching modifies the local metric near the moving inner wall, stable parameter combinations in $(a,\tau_b)$ cannot be assumed a priori. To map where numerical wall modes grow or remain damped, we linearize one complete discrete time step $\mathcal F$ (comprising collision, geometric and viscous sources, perturbation streaming, and both cylinder wall updates) around the analytic laminar first-order Chapman--Enskog state $\bar N_0$. Exploiting azimuthal and axial periodicity, perturbations decompose into Fourier modes $(m,n)$:
\begin{equation}
 \delta\bar N^{n+1}=A\delta\bar N^n,\quad A=D\mathcal F(\bar N_0),\qquad
 \delta\bar N_{j,\alpha}=v_{j,\alpha}
 \exp\left[2\pi\mathrm{i}\left(\frac{mk_\theta}{N_\theta}
                             +\frac{nk_z}{N_z}\right)\right].
 \label{eq:linearization}
\end{equation}
Retaining all 27 populations at every radial node $j=0,\ldots,N_r-1$ yields a block eigenvalue problem for each Fourier pair $(m,n)$:
\begin{equation}
 A_{mn}\bm v=\lambda\bm v,\qquad
 A_{mn}\in\mathbb C^{27N_r\times27N_r},\qquad
 n_e=\frac1{\log|\lambda|}\quad (|\lambda|>1),
 \label{eq:eigenproblem}
\end{equation}
where $n_e$ is the e-folding time in lattice steps whenever a mode grows ($|\lambda|>1$).

The modal sweep is performed at $N_r=108$ (giving $2916\times2916$ complex blocks) for the bare geometric operator with both defect terms disabled ($R_D=0$, $C_s=0$), while retaining the metric-isotropic/deviatoric stress split, connection sources, and moving-wall update. This isolates how stretching $a$ and bulk relaxation $\tau_b$ govern the baseline discrete wall operator before adding the hybrid correction. An eigenvalue $|\lambda|>1$ demonstrates linear growth of a frozen-base mode; conversely, $|\lambda|<1$ along the searched branches indicates linear damping of those modes for the reduced operator, providing a practical screening criterion rather than a full nonlinear stability proof for the evolving turbulent flow.

\subsection{Diagnostics and comparison protocol}\label{sec:diagnostics}
For the production and auxiliary runs, global kinetic energy and enstrophy follow the nondimensional, density-weighted benchmark definitions of Wang and Jourdan~\cite{wang2021} (their Eqs.~31--32):
\begin{equation}
 \hat E=\frac{\sum J\rho|\bm u|^2}{\rho_0U_w^2\sum J},\qquad
 \hat\Omega=\frac{d^2\sum J\rho|\nabla\times\bm u|^2}{\rho_0U_w^2\sum J}.
 \label{eq:diagnostics}
\end{equation}
Because the $\mathrm{Ma}=0.1$ reference DNS of Ref.~\cite{wang2021} is compressible and includes density weighting to account for density variations, Eq.~\eqref{eq:diagnostics} matches the reference benchmark definitions directly (with $\rho_0$ denoting the reference mean density and no factor $1/2$). The cylindrical curl is evaluated with fourth-order finite differences and one-sided radial closures. The independent curvilinear--Cartesian comparison in Section~\ref{sec:cartesian} instead uses unweighted velocity and vorticity integrals (the constant-density form of Eq.~\eqref{eq:diagnostics}, corresponding to the incompressible integrands in Eqs.~23--24 of Ref.~\cite{wang2021}) with a sixth-order centered curl, along with separate bulk-relaxation and radial-row conventions, and is therefore reported independently.

To separate mean-profile and fluctuating contributions, we define the density-weighted cylindrical shell average $\widetilde{\bm v}(r)=\sum_{\theta,z}J\rho\bm v/\sum_{\theta,z}J\rho$ and fluctuation $\bm v'=\bm v-\widetilde{\bm v}$ for both velocity and vorticity, giving
\begin{equation}
 \hat E=\hat E_m+\hat E',\qquad \hat\Omega=\hat\Omega_m+\hat\Omega'.
 \label{eq:decomposition}
\end{equation}
For enstrophy, the shell average is applied directly to the vorticity field rather than taking the curl of the mean velocity.

Inner-wall torque is evaluated using both wall velocity gradients and linkwise momentum exchange. With positive $T_i$ denoting driving torque exerted on the fluid,
\begin{equation}
 C_T=\frac{T_i}{\tfrac12\pi\rho_0U_w^2r_i^2L},\qquad
 C_f=\frac{C_T}{2},\qquad
 C_{T,\rm lam}=\frac{8}{\Rey\eta(1+\eta)},\qquad
 Nu_\omega=\frac{C_T}{C_{T,\rm lam}}.
 \label{eq:torque}
\end{equation}
The gradient estimate $C_T^\nabla=-4\rho_0\nu\langle\partial_ru_\theta-U_w/r_i\rangle_w/(\rho_0U_w^2)$ computes $\partial_r u_\theta$ from a fourth-degree interpolating polynomial through the wall and the first four mapped fluid centers. From two consecutive momentum-exchange evaluations, we form the two-step average and half-difference
\begin{equation}
 \overline C_T^{\rm ME}=\tfrac12(C_T^{(n)}+C_T^{(n+1)}),\qquad
 A_T=\frac{\Delta C_T}{2}=\tfrac12|C_T^{(n+1)}-C_T^{(n)}|.
 \label{eq:parity}
\end{equation}
The half-difference $A_T$ captures period-two step-to-step oscillation together with the smooth single-step drift, whose magnitude scales with the time-step increment and therefore differs between the uniform and stretched lattice-unit gauges.

Global energy and enstrophy are compared against Fig.~3 of Wang and Jourdan~\cite{wang2021}, and inner-wall torque against their Fig.~9, obtained from their high-order $P5$ flux-reconstruction/correction-procedure-via-reconstruction DNS. Pointwise comparison is restricted to the deterministic transition window $\hat t\leq 33.5$ using four reference checkpoints:
\begin{equation}
\begin{array}{c|rrrr}
j&1&2&3&4\\\hline
\hat t_j&22.058&24.016&27.200&33.500\\
\hat E_{\rm ref,j}&0.191878&0.185326&0.174734&0.155031\\
\hat\Omega_{\rm ref,j}&16.815&15.290&16.711&13.654
\end{array}.
\label{eq:reference_values}
\end{equation}
The published $P5$ curves were digitized at 20 energy samples and 145 enstrophy samples, introducing minor digitization and interpolation uncertainty. In addition, Ref.~\cite{wang2021} does not specify which $P5$ mesh underlies those plotted curves. Fixed-time values are linearly interpolated between saved outputs (recorded every $\Delta\hat t_{\rm out}\approx 0.2$), while transition enstrophy extrema are located independently in $[20,23]$, $[23,25.5]$, and $[25.5,30]$ via a local quadratic fit through the sampled extremum and its two neighbors whenever the vertex lies between them. Beyond $\hat t=33.5$, chaotic divergence prevents pointwise comparison against a single turbulent realization, so late-time histories are compared qualitatively and via finite-window averages.

To provide consistent comparison benchmarks across the transition window, we monitor the practical targets
\begin{equation}
 |\hat t_{h,k}-\hat t_{\rm ref,k}|\leq0.5,\qquad
 \left|\frac{\hat\Omega_{h,k}}{\hat\Omega_{\rm ref,k}}-1\right|\leq0.05,
 \qquad
 \left|\frac{\langle\overline C_{T,i}^{\rm ME}\rangle}
 {\langle C_{T,i}^{\rm ref}\rangle}-1\right|\leq0.05,
 \label{eq:assessment_bands}
\end{equation}
with mean torque evaluated over $20\leq\hat t\leq33.5$ using trapezoidal integration with linearly interpolated endpoints. Signed errors are always reported alongside these targets.

\section{Results and discussion}\label{sec:results}
\subsection{Global flow evolution and grid refinement}
\label{sec:production}

Table~\ref{tab:runs} summarizes the six curvilinear simulations carried out at two three-dimensional resolutions: $N_r=108$ ($74.68848$ million fluid sites) and $N_r=148$ ($191.732224$ million fluid sites), where increasing $N_r$ scales the azimuthal and axial node counts proportionally. Throughout Sections~\ref{sec:production}--\ref{sec:sensitivity}, r108 and r148 denote $N_r=108$ and $148$ fluid centers across the gap; U and S denote uniform ($a=0$) and wall-clustered ($a=0.33$) radial grids; and NC and H denote omission of the diagonal third-moment correction and use of the hybrid correction in Eq.~\eqref{eq:hybrid}, respectively. The four production runs ($\mathrm{U}_{\mathrm{NC}}^{108,148}$ at $(a=0,\tau_b=0.6)$ and $\mathrm{S}_{\mathrm{H}}^{108,148}$ at $(a=0.33,\tau_b=1)$) all complete the target interval $\hat t=75$. Table~\ref{tab:runs} also lists the two auxiliary uniform-hybrid runs $\mathrm{U}_{\mathrm{H}}^{108,148}$ at $(a=0,\tau_b=1)$, which hold the hybrid correction and $\tau_b=1$ identical to $\mathrm{S}_{\mathrm{H}}$ while reverting to a uniform grid; their late-time blow-up is examined together with the modal stability map in Section~\ref{sec:wall_modes}. Table~\ref{tab:configuration_matrix} summarizes how these six nonlinear cases populate the $(a,\tau_b,\text{correction})$ parameter space. Note that the independent curvilinear--Cartesian comparison in Section~\ref{sec:cartesian} uses a separate radial-row convention stated there.

\begin{table}[htbp]
\centering\small
\caption{Summary of the six curvilinear Taylor--Couette simulations. Superscripts denote the radial fluid node count $N_r$; U and S denote uniform ($a=0$) and wall-clustered ($a=0.33$) radial grids, and NC and H denote no diagonal third-moment correction and the hybrid correction, respectively. The first four cases are the production runs ($\hat t_{\rm end}=75$); the last two are auxiliary uniform-hybrid runs probing $(a=0,\tau_b=1)$, where $\mathrm{U}_{\mathrm{H}}^{108}$ terminates at $\hat t=42.386$ and $\mathrm{U}_{\mathrm{H}}^{148}$ develops late-time inner-wall blow-up after $\hat t\approx 60$.}\label{tab:runs}
\begin{tabular}{@{}lrrrrr@{}}
\toprule
Case & $N_r$ & $a$ & $\tau_b$ & Correction & $\hat t_{\rm end}$\\
\midrule
$\mathrm{U}_{\mathrm{NC}}^{108}$ & 108 & 0 & 0.6 & None & 75.000\\
$\mathrm{U}_{\mathrm{NC}}^{148}$ & 148 & 0 & 0.6 & None & 75.000\\
$\mathrm{S}_{\mathrm{H}}^{108}$ & 108 & 0.33 & 1 & Hybrid & 75.000\\
$\mathrm{S}_{\mathrm{H}}^{148}$ & 148 & 0.33 & 1 & Hybrid & 75.000\\
$\mathrm{U}_{\mathrm{H}}^{108}$ & 108 & 0 & 1 & Hybrid & 42.386\\
$\mathrm{U}_{\mathrm{H}}^{148}$ & 148 & 0 & 1 & Hybrid & 75.000\\
\bottomrule
\end{tabular}
\end{table}

\begin{figure}[htbp]\centering
\includegraphics[width=.74\linewidth]{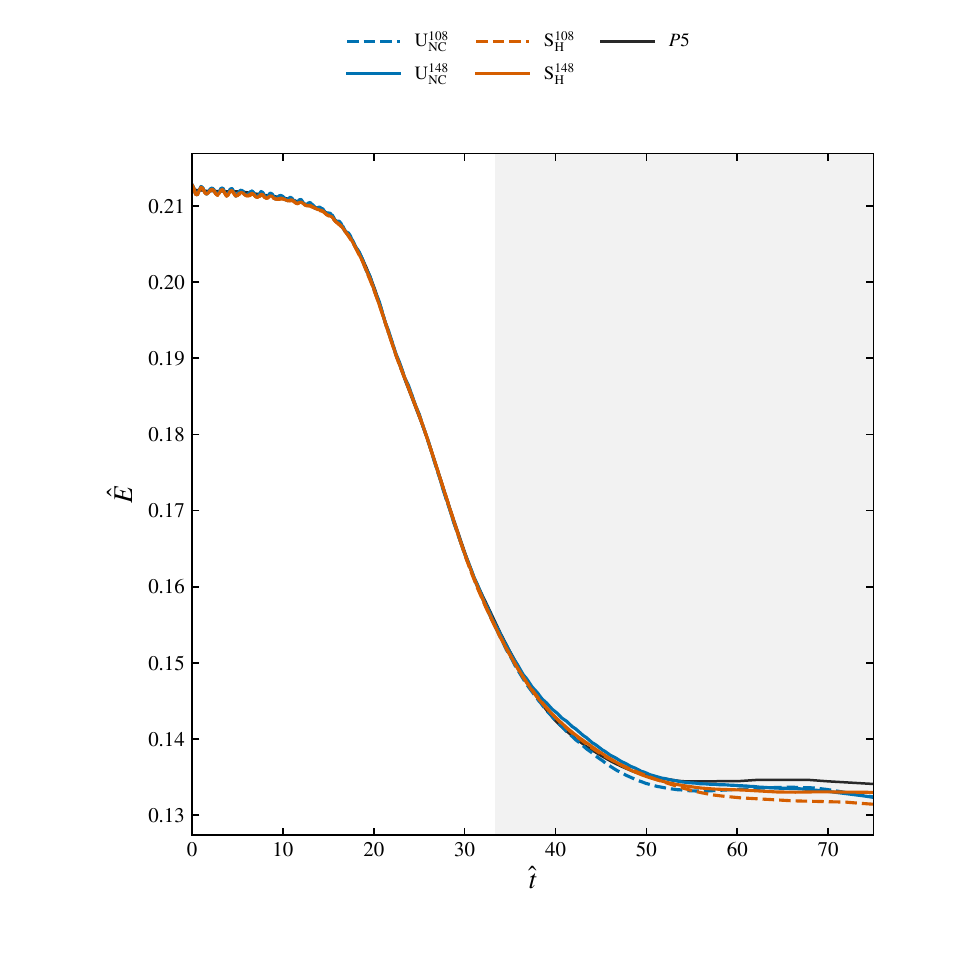}
\caption{Global kinetic energy of the four production simulations and the $P5$ DNS reference~\cite{wang2021}. The shaded region begins at $\hat t=33.5$, beyond the deterministic pointwise comparison window. Case labels U, S, NC, and H are defined in Table~\ref{tab:runs}; line style distinguishes resolution.}\label{fig:energy}
\end{figure}

\begin{figure}[htbp]\centering
\includegraphics[width=.74\linewidth]{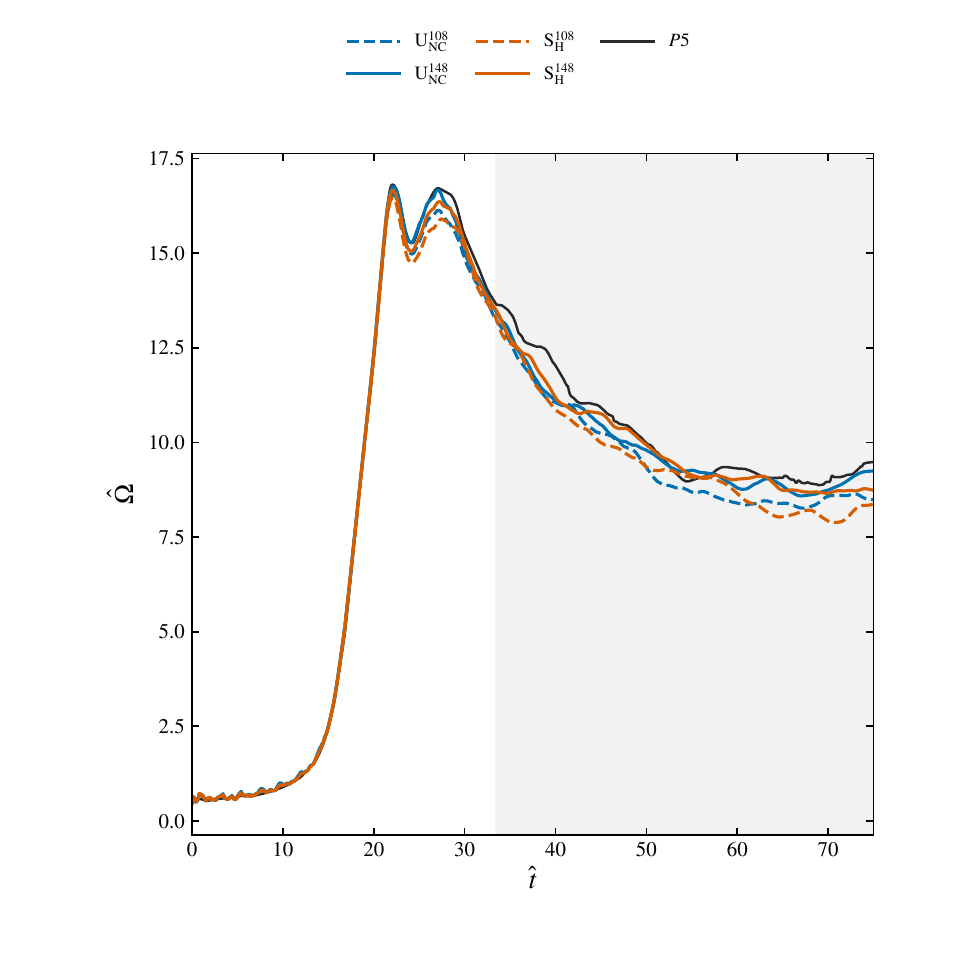}
\caption{Global enstrophy with the same case encoding and time interval as Fig.~\ref{fig:energy}. Independently located extrema are listed in Table~\ref{tab:landmarks}, and fixed-time checkpoint errors in Table~\ref{tab:checkpoint_errors}.}\label{fig:enstrophy}
\end{figure}

Figures~\ref{fig:energy} and \ref{fig:enstrophy} compare the global kinetic energy and enstrophy histories of the four production simulations with the high-order $P5$ DNS reference of Wang and Jourdan~\cite{wang2021}. All four cases reproduce the initial energy decay, the laminar-to-transitional onset, the rapid rise to two distinct enstrophy maxima separated by an intervening minimum, and the subsequent turbulent decay. While kinetic energy agrees closely across all runs, enstrophy provides a much sharper measure of spatial resolution because it depends directly on velocity gradients.

Grid refinement from r108 to r148 systematically reduces errors relative to the $P5$ DNS reference for both uniform and wall-clustered grids. On the uniform curvilinear grid, $\mathrm{U}_{\mathrm{NC}}^{148}$ achieves close agreement with the high-order DNS across the entire transition: its independently located enstrophy extrema (Table~\ref{tab:landmarks}) differ from the reference in amplitude by only $-0.12\%$, $-0.26\%$, and $-0.20\%$ at the first peak, intervening minimum, and second peak, respectively, with timing offsets well below the output spacing ($\Delta\hat t_{\rm out}\approx 0.2$). Over the four fixed checkpoints (Table~\ref{tab:checkpoint_errors}; complete values in Appendix~\ref{app:checkpoint_values}), uniform refinement reduces the energy RMS discrepancy from $0.254\%$ to $0.166\%$ and the enstrophy RMS discrepancy from $2.615\%$ to $0.790\%$.

On the wall-clustered grids ($\mathrm{S}_{\mathrm{H}}^{108,148}$), the hybrid correction preserves the laminar evolution and the onset of transition with no appreciable deviation from either the uniform runs or the DNS reference, and both resolutions satisfy the comparison targets in Eq.~\eqref{eq:assessment_bands}. Refining from r108 to r148 reduces the four-checkpoint enstrophy RMS error from $3.572\%$ to $1.489\%$ (energy RMS from $0.231\%$ to $0.212\%$) and brings the independently located extremum amplitude errors down to $-0.86\%$, $-1.59\%$, and $-2.05\%$. These peaks remain slightly lower than on the uniform grid, particularly at the second maximum. The difference reflects the radial resolution redistribution of Eq.~\eqref{eq:map}: at fixed $N_r$, reducing the wall spacing by $33\%$ widens the mid-gap spacing by $33\%$. Unlike an external boundary layer with a passive free stream, the Taylor--Couette gap interior is filled with developing vortices and shear layers that contribute strongly to global enstrophy, so coarser core spacing attenuates the peak velocity gradients. Consistent with this mechanism, Table~\ref{tab:checkpoint_errors} shows that over the transition window prior to late-time blow-up, $\mathrm{U}_{\mathrm{H}}^{148}$ (which shares $\tau_b=1$ and the hybrid correction with $\mathrm{S}_{\mathrm{H}}^{148}$ but retains uniform core spacing) yields an intermediate enstrophy RMS discrepancy of $1.079\%$, between $\mathrm{U}_{\mathrm{NC}}^{148}$ ($0.790\%$) and $\mathrm{S}_{\mathrm{H}}^{148}$ ($1.489\%$). In the turbulent decay beyond $\hat t=33.5$, the stretched r148 trajectory approaches the DNS reference over portions of the decay and tracks the uniform trajectory elsewhere, showing no systematic late-time gain or penalty. Introducing smooth wall clustering together with the hybrid correction thus leaves the underlying curvilinear dynamics intact through $\hat t=75$.

\begin{table}[htbp]
\centering\small
\caption{Independently located transition enstrophy extrema for the four production runs. Indices $k=1,2,3$ denote the first maximum, intervening minimum, and second maximum. Here $\Delta\hat t_k=\hat t_{h,k}-\hat t_{\rm ref,k}$ and $e_{\Omega,k}=100(\hat\Omega_{h,k}/\hat\Omega_{\rm ref,k}-1)$, obtained from a local quadratic fit through three adjacent samples (output spacing $\Delta\hat t_{\rm out}\approx 0.2$).}\label{tab:landmarks}
\begin{tabular}{@{}lrrrrr@{}}
\toprule
Case & $k$ & $\hat t_{h,k}$ & $\hat\Omega_{h,k}$ & $\Delta\hat t_k$ & $e_{\Omega,k}$ (\%)\\
\midrule
$\mathrm{U}_{\mathrm{NC}}^{108}$ & 1 & 22.091 & 16.5840 & +0.033 & -1.37\\
$\mathrm{U}_{\mathrm{NC}}^{108}$ & 2 & 24.192 & 14.9767 & +0.176 & -2.05\\
$\mathrm{U}_{\mathrm{NC}}^{108}$ & 3 & 27.073 & 16.1399 & -0.127 & -3.42\\
$\mathrm{U}_{\mathrm{NC}}^{148}$ & 1 & 22.117 & 16.7943 & +0.059 & -0.12\\
$\mathrm{U}_{\mathrm{NC}}^{148}$ & 2 & 24.113 & 15.2498 & +0.097 & -0.26\\
$\mathrm{U}_{\mathrm{NC}}^{148}$ & 3 & 27.052 & 16.6779 & -0.148 & -0.20\\
$\mathrm{S}_{\mathrm{H}}^{108}$ & 1 & 22.053 & 16.4664 & -0.005 & -2.07\\
$\mathrm{S}_{\mathrm{H}}^{108}$ & 2 & 24.205 & 14.7384 & +0.189 & -3.61\\
$\mathrm{S}_{\mathrm{H}}^{108}$ & 3 & 27.430 & 15.9150 & +0.230 & -4.76\\
$\mathrm{S}_{\mathrm{H}}^{148}$ & 1 & 22.079 & 16.6707 & +0.021 & -0.86\\
$\mathrm{S}_{\mathrm{H}}^{148}$ & 2 & 24.127 & 15.0472 & +0.111 & -1.59\\
$\mathrm{S}_{\mathrm{H}}^{148}$ & 3 & 27.244 & 16.3693 & +0.044 & -2.05\\
\bottomrule
\end{tabular}
\end{table}

\begin{table}[htbp]
\centering\small
\caption{Four-checkpoint relative discrepancies (\%) from the $P5$ DNS reference~\cite{wang2021}. RMS columns combine the four signed relative errors at $\hat t_1$--$\hat t_4$; $e_{\Omega,j}$ is evaluated at the fixed reference times rather than at the numerical extrema. The auxiliary $\mathrm{U}_{\mathrm{H}}$ runs are evaluated over the transition window prior to late-time blow-up.}\label{tab:checkpoint_errors}
\begin{tabular}{@{}lrrrrrr@{}}
\toprule
Case & $\varepsilon_{E,\rm rms}$ & $\varepsilon_{\Omega,\rm rms}$ & $e_{\Omega,1}$ & $e_{\Omega,2}$ & $e_{\Omega,3}$ & $e_{\Omega,4}$\\
\midrule
$\mathrm{U}_{\mathrm{NC}}^{108}$ & 0.254 & 2.615 & -1.40 & -1.91 & -3.46 & -3.13\\
$\mathrm{U}_{\mathrm{NC}}^{148}$ & 0.166 & 0.790 & -0.27 & -0.04 & -0.34 & -1.52\\
$\mathrm{S}_{\mathrm{H}}^{108}$ & 0.231 & 3.572 & -2.07 & -3.44 & -5.08 & -3.00\\
$\mathrm{S}_{\mathrm{H}}^{148}$ & 0.212 & 1.489 & -0.87 & -1.53 & -2.06 & -1.25\\
$\mathrm{U}_{\mathrm{H}}^{108}$ & 0.227 & 3.161 & -1.65 & -2.56 & -4.04 & -3.79\\
$\mathrm{U}_{\mathrm{H}}^{148}$ & 0.204 & 1.079 & -0.78 & -1.15 & -1.36 & -0.94\\
\bottomrule
\end{tabular}
\end{table}

\begin{table}[htbp]
\centering\small
\caption{Parameter-space matrix of the nonlinear simulations across stretching amplitude $a$, bulk relaxation time $\tau_b$, and stress-correction mode. Combinations not simulated directly are examined linearly by the frozen-base modal analysis in Section~\ref{sec:wall_modes}.}\label{tab:configuration_matrix}
\begin{tabular}{@{}rrll@{}}
\toprule
$a$ & $\tau_b$ & Correction & Status\\
\midrule
0 & 0.6 & NC & Production ($N_r=108,148$)\\
0 & 0.6 & H & Not simulated\\
0 & 1 & NC & Not simulated\\
0 & 1 & H & Auxiliary ($N_r=108,148$)\\
0.33 & 0.6 & NC & Not simulated\\
0.33 & 0.6 & H & Not simulated\\
0.33 & 1 & NC & Not simulated\\
0.33 & 1 & H & Production ($N_r=108,148$)\\
\bottomrule
\end{tabular}
\end{table}

\begin{figure}[htbp]\centering
\includegraphics[width=.94\linewidth]{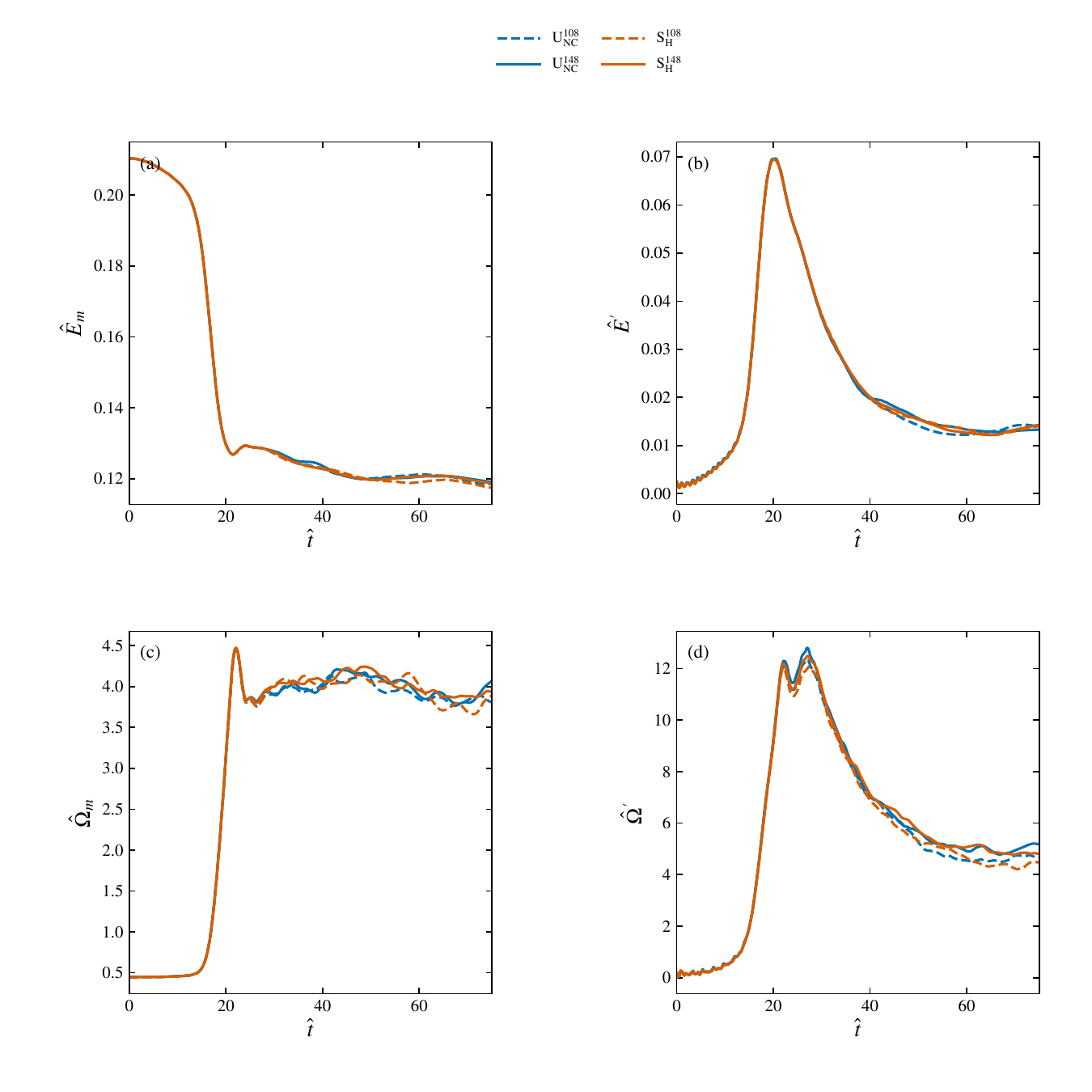}
\caption{Density-weighted shell-mean and fluctuating decomposition defined by Eq.~\eqref{eq:decomposition}: (a) $\hat E_m$; (b) $\hat E'$; (c) $\hat\Omega_m$; (d) $\hat\Omega'$.}\label{fig:split}
\end{figure}

Figure~\ref{fig:split} separates the shell-mean and fluctuating contributions defined in Eq.~\eqref{eq:decomposition}. The fluctuating enstrophy $\hat\Omega'$ accounts for most of the two-peak transition signal, confirming that three-dimensional interior shear structures govern the peak enstrophy deficit on the core-coarsened stretched grid, while the shell-mean component $\hat\Omega_m$ remains substantial throughout the turbulent decay. Together, the two resolutions confirm consistent improvement under three-dimensional refinement across both grid families, while late-time differences beyond $\hat t=33.5$ reflect distinct turbulent trajectories.

Table~\ref{tab:tc_conservation} summarizes the global conservation, kinetic consistency, and admissibility diagnostics at $N_r=148$. Both uniform and stretched runs maintain relative mass deviations at or below $1.12\times10^{-15}$, density fluctuations below $1.5\%$, maximum local Mach numbers below $0.14$, and strictly positive populations across all saved diagnostic times. Here $\epsilon_{\mathrm{CE}}$ is the maximum absolute value of the volume-mean residual $\langle R_{\mathrm{CE}}:S\rangle_V$; for the hybrid stretched run, the monitored transport-defect residual cancels algebraically via Eq.~\eqref{eq:cecancel}, so the recorded value ($4.14\times10^{-25}$) serves as a direct consistency check on that cancellation rather than an independent accuracy metric.

\begin{table}[htbp]
    \centering
    \caption{Conservation, kinetic consistency, and numerical
    admissibility diagnostics for the uniform and stretched
    curvilinear Taylor--Couette production runs at $N_r=148$.}
    \label{tab:tc_conservation}
    \begin{tabular}{@{}lrrrrr@{}}
        \toprule
        & \multicolumn{2}{c}{Conservation and consistency}
        & \multicolumn{3}{c}{Numerical admissibility} \\
        \cmidrule(lr){2-3}
        \cmidrule(l){4-6}
        Grid & $\epsilon_M$ & $\epsilon_{\mathrm{CE}}$
             & $\epsilon_\rho$ & $\mathrm{Ma}_{\max}$
             & $f_{\min}$ \\
        \midrule
        Uniform ($\mathrm{U}_{\mathrm{NC}}^{148}$)
            & $1.55\times10^{-16}$
            & $5.80\times10^{-11}$
            & $1.452\times10^{-2}$
            & $0.1298$
            & $2.204\times10^{-3}$ \\
        Stretched ($\mathrm{S}_{\mathrm{H}}^{148}$, $a=0.33$)
            & $1.12\times10^{-15}$
            & $4.14\times10^{-25}$
            & $1.422\times10^{-2}$
            & $0.1316$
            & $1.344\times10^{-4}$ \\
        \bottomrule
    \end{tabular}
\end{table}

\FloatBarrier
\subsection{Velocity fields during transition}
\label{sec:velocity_fields}

\begin{figure}[htbp]\centering
\includegraphics[width=.94\linewidth]{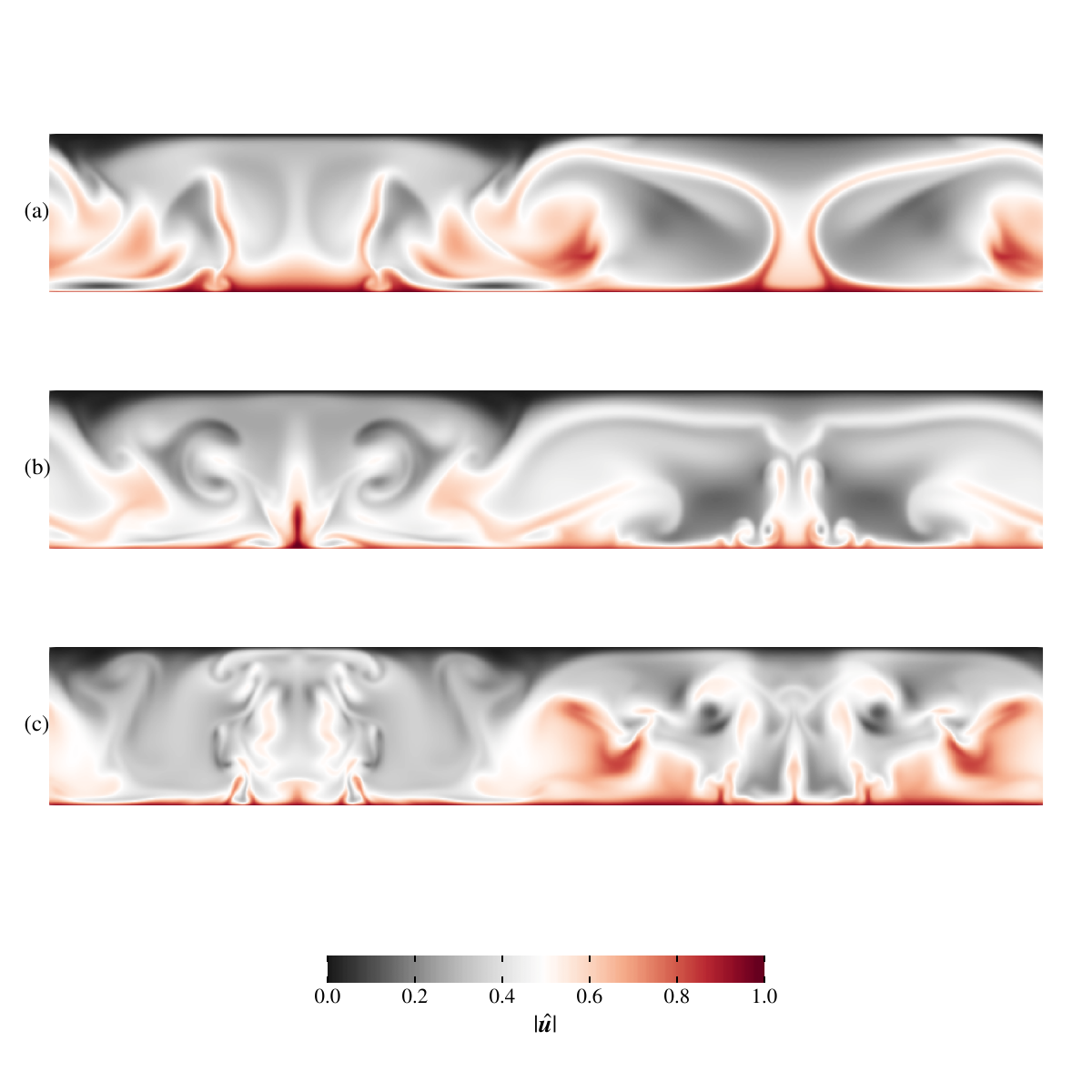}
\caption{Velocity-magnitude fields at three stages of transition: (a) first enstrophy maximum, (b) intervening minimum, and (c) second maximum. Broad organized structures progressively deform and break down into finer gap-spanning features. The color bar beneath panel (c) shows $|\hat{\bm u}|=|\bm u|/U_w$ from $0$ to $1$.}\label{fig:velocity_evolution}
\end{figure}

Figure~\ref{fig:velocity_evolution} visualizes the normalized velocity magnitude $|\hat{\bm u}|=|\bm u|/U_w$ at the three enstrophy landmarks: the first maximum, the intervening minimum, and the second maximum. At the first maximum, broad organized structures span the gap, separated by thin shear layers where high-speed fluid from the moving inner wall penetrates outward in elongated curved plumes; the coexistence of these coherent rolls and thin shear fronts produces the first enstrophy peak. At the intervening minimum, the large structures remain visible but roll into broader curved and spiral patterns with gentler interior gradients, showing that the dip in global enstrophy reflects flow reorganization rather than relaminarization, while sharp gradients persist near the moving inner wall. By the second maximum, the structures break down into numerous folds, narrow protrusions, and finer-scale features distributed across the entire gap, driving renewed gradient production and the second rise in enstrophy. These gap-spanning fine structures also illustrate why radial core resolution directly affects the second enstrophy peak.

\FloatBarrier
\subsection{Wall torque, numerical diagnostics, and GPU throughput}
\label{sec:diagnostics_performance}

\begin{figure}[htbp]\centering
\includegraphics[width=.94\linewidth]{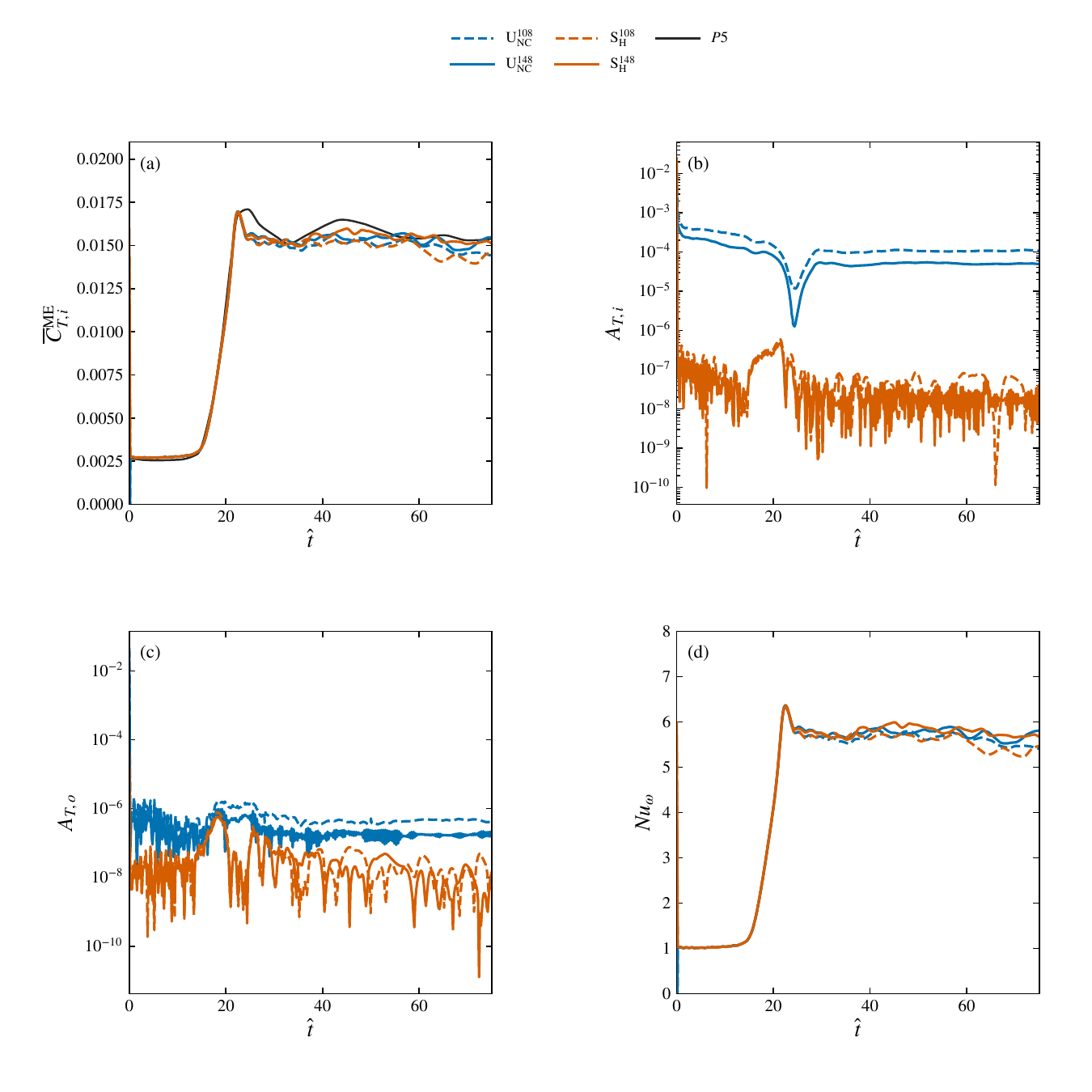}
\caption{Production wall-torque diagnostics: (a) two-step inner momentum-exchange torque and $P5$ reference~\cite{wang2021}; (b,c) inner and outer consecutive-step half-differences $A_{T,i}$ and $A_{T,o}$ from Eq.~\eqref{eq:parity}; (d) inner torque enhancement $Nu_\omega$. Panels (a,d) display the post-initialization range; initial startup impulses are excluded from all transition-window means.}\label{fig:torque}
\end{figure}

Figure~\ref{fig:torque} and Table~\ref{tab:torque_accuracy} evaluate inner-wall torque across the transition and turbulent decay. In Fig.~\ref{fig:torque}(a,d), both grid families capture the sharp transition rise in torque and Nusselt number $Nu_\omega$, and mesh refinement improves agreement with the $P5$ reference. Over $20\leq\hat t\leq33.5$, the time-mean two-step momentum-exchange torque $\langle\overline C_{T,i}^{\rm ME}\rangle$ differs from the reference mean ($0.015785$) by $-4.31\%$, $-2.89\%$, $-3.95\%$, and $-3.23\%$ for $\mathrm{U}_{\mathrm{NC}}^{108}$, $\mathrm{U}_{\mathrm{NC}}^{148}$, $\mathrm{S}_{\mathrm{H}}^{108}$, and $\mathrm{S}_{\mathrm{H}}^{148}$, respectively, meeting the $5\%$ comparison band in Eq.~\eqref{eq:assessment_bands} in all four cases. The fourth-degree polynomial wall-gradient estimator $C_T^\nabla$ exhibits slightly larger negative discrepancies ($-5.24\%$ to $-6.76\%$). In Fig.~\ref{fig:torque}(b,c), the consecutive-step half-difference $A_T$ is smaller on the stretched grids ($\langle A_{T,i}\rangle\sim 10^{-7}$, or $0.0006\%$--$0.0008\%$ of mean torque) than on the uniform grids ($\sim 10^{-5}$, or $0.24\%$--$0.50\%$ of mean torque). Because mean torque errors at $N_r=148$ remain closely comparable ($-2.89\%$ uniform versus $-3.23\%$ stretched), the smaller step-to-step signal reflects a reduced alternating component rather than improved mean wall-stress accuracy.

\begin{table}[htbp]
\centering\small
\caption{Inner-wall torque over $20\leq\hat t\leq33.5$ relative to the $P5$ DNS reference mean ($0.015785$). Here $e_T^{\rm ME}$ and $e_T^\nabla$ are signed discrepancies of the time-mean momentum-exchange and wall-gradient coefficients, $\langle A_{T,i}\rangle$ is the mean consecutive-step half-difference, and $r_A=100\langle A_{T,i}\rangle/|\langle\overline C_{T,i}^{\rm ME}\rangle|$.}\label{tab:torque_accuracy}
\begin{tabular}{@{}lrrrrr@{}}
\toprule
Case & $\langle\overline C_{T,i}^{\rm ME}\rangle$ & $e_T^{\rm ME}$ (\%) & $e_T^\nabla$ (\%) & $\langle A_{T,i}\rangle$ & $r_A$ (\%)\\
\midrule
$\mathrm{U}_{\mathrm{NC}}^{108}$ & 0.015105 & -4.31 & -6.76 & $7.54\times10^{-5}$ & 0.499\\
$\mathrm{U}_{\mathrm{NC}}^{148}$ & 0.015329 & -2.89 & -5.54 & $3.62\times10^{-5}$ & 0.236\\
$\mathrm{S}_{\mathrm{H}}^{108}$ & 0.015162 & -3.95 & -5.24 & $1.27\times10^{-7}$ & 0.000835\\
$\mathrm{S}_{\mathrm{H}}^{148}$ & 0.015275 & -3.23 & -5.64 & $8.86\times10^{-8}$ & 0.00058\\
$\mathrm{U}_{\mathrm{H}}^{108}$ & 0.015063 & -4.57 & -7.01 & $7.44\times10^{-5}$ & 0.494\\
$\mathrm{U}_{\mathrm{H}}^{148}$ & 0.015232 & -3.50 & -6.13 & $3.67\times10^{-5}$ & 0.241\\
\bottomrule
\end{tabular}
\end{table}

\begin{figure}[htbp]\centering
\includegraphics[width=.94\linewidth]{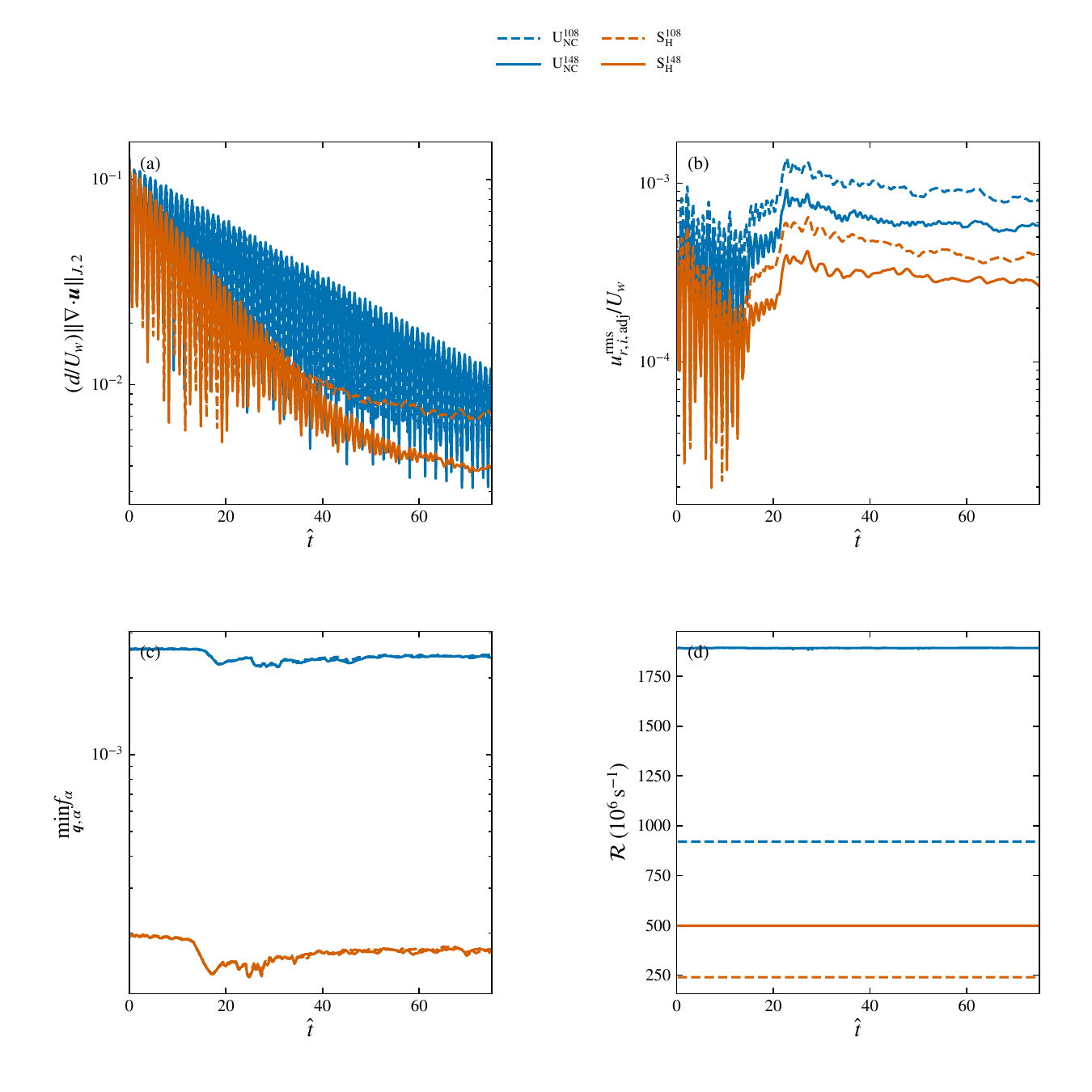}
\caption{Production diagnostics through $\hat t=75$: (a) normalized volume-weighted divergence RMS; (b) inner-wall-adjacent radial-velocity RMS; (c) minimum physical population; (d) global advance throughput (omitting the startup zero-rate record).}\label{fig:health_performance}
\end{figure}

Figure~\ref{fig:health_performance} tracks four supplementary production diagnostics through $\hat t=75$: volume-weighted divergence RMS $(d/U_w)\|\nabla\!\cdot\bm u\|_{J,2}$, inner-wall-adjacent radial-velocity RMS $u_{r,i,\mathrm{adj}}^{\mathrm{rms}}/U_w$, minimum physical population $\min_{\bm q,\alpha}f_\alpha$, and global advance throughput $\mathcal R$. The normalized divergence RMS decays steadily in all four cases, with lower oscillation amplitude on the stretched configurations (which also employ a larger bulk relaxation time $\tau_b=1$ than the uniform runs' $\tau_b=0.6$). Similarly, the radial-velocity RMS at the first fluid layer next to the inner cylinder is lower on the stretched grids and decreases under refinement; however, because wall clustering places the first fluid center $33\%$ closer to the impermeable wall where $u_r=0$, the uniform and stretched samples are evaluated at different physical distances from the wall and should not be read as an error reduction at a common location. The minimum physical population stays strictly positive throughout transition and decay ($\approx 2.2\times10^{-3}$ on uniform grids and $\approx 1.3\times10^{-4}$ on stretched grids, consistent with the narrower metric-dependent equilibrium weights under stretching).

\begin{figure}[htbp]\centering
\includegraphics[width=.74\linewidth]{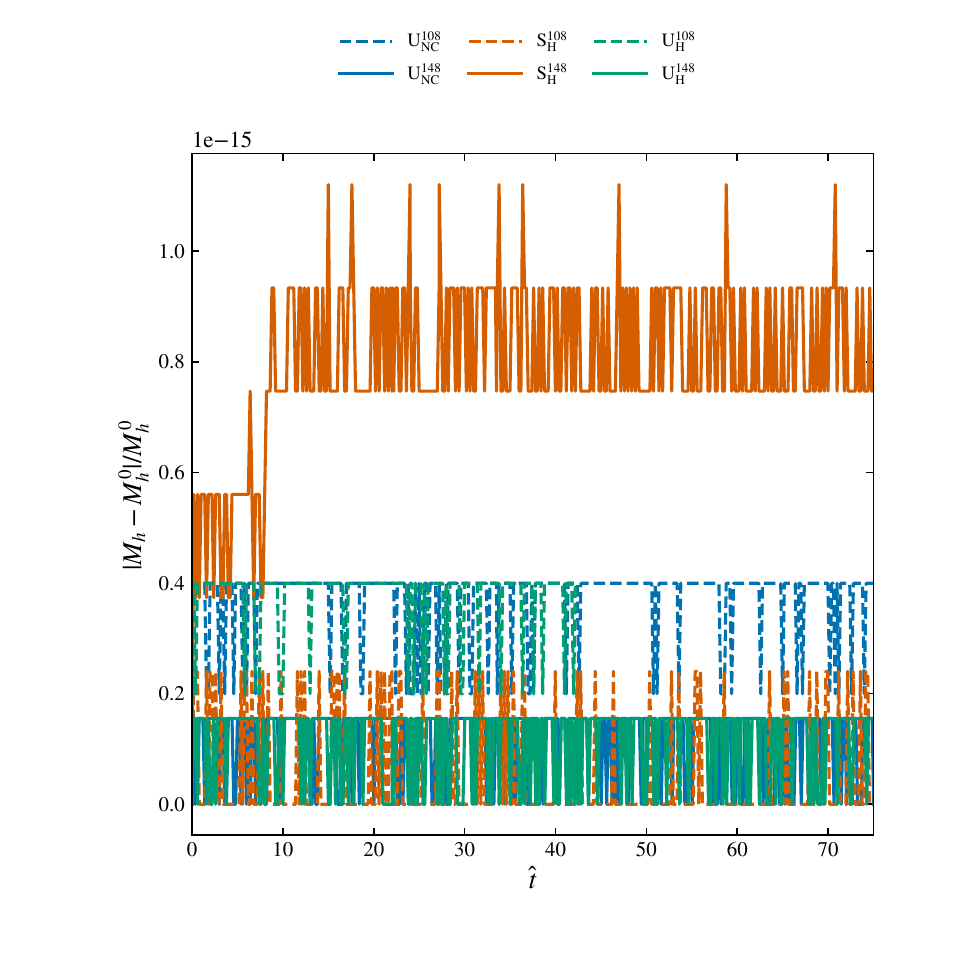}
\caption{Absolute relative mass deviation $|M_h-M_h^0|/M_h^0$ across the saved diagnostic outputs for all six simulations. The $\mathrm{U}_{\mathrm{H}}^{108}$ curve terminates at $\hat t=42.386$; exact zeros are retained on the linear vertical scale.}\label{fig:mass}
\end{figure}

Global discrete mass $M_h=\sum_{\bm q,\alpha}\bar N_\alpha=\sum J\rho$ is monitored across all six simulations in Table~\ref{tab:mass} and Fig.~\ref{fig:mass}. The maximum sampled relative mass deviation does not exceed $1.12\times10^{-15}$ in any run, including the auxiliary uniform-hybrid trajectories that undergo late-time numerical growth. This agrees with the exact discrete mass balance of the collision, source, perturbation-streaming, and paired wall-reflection steps derived in Appendix~\ref{app:mass}.

\begin{table}[htbp]
\centering\small
\caption{Maximum sampled relative mass deviation $\epsilon_M^{\max}=\max_{n\in\mathcal S}|M_h^n-M_h^0|/M_h^0$, final signed deviation, time of maximum deviation, and minimum physical population across the saved diagnostic outputs $\mathcal S$. No negative populations occur in any simulation.}\label{tab:mass}
\begin{tabular}{@{}lrrrr@{}}
\toprule
Case & $\epsilon_M^{\max}$ & $(M_h^{\rm end}-M_h^0)/M_h^0$ & $\hat t(\epsilon_M^{\max})$ & $\min_{\mathcal S}f_\alpha$\\
\midrule
$\mathrm{U}_{\mathrm{NC}}^{108}$ & $4.00\times10^{-16}$ & $-4.00\times10^{-16}$ & 0.200 & $2.22\times10^{-3}$\\
$\mathrm{U}_{\mathrm{NC}}^{148}$ & $1.55\times10^{-16}$ & $0$ & 0.200 & $2.20\times10^{-3}$\\
$\mathrm{S}_{\mathrm{H}}^{108}$ & $2.40\times10^{-16}$ & $0$ & 0.200 & $1.35\times10^{-4}$\\
$\mathrm{S}_{\mathrm{H}}^{148}$ & $1.12\times10^{-15}$ & $-7.47\times10^{-16}$ & 14.996 & $1.34\times10^{-4}$\\
$\mathrm{U}_{\mathrm{H}}^{108}$ & $4.00\times10^{-16}$ & $-4.00\times10^{-16}$ & 0.200 & $2.22\times10^{-3}$\\
$\mathrm{U}_{\mathrm{H}}^{148}$ & $1.55\times10^{-16}$ & $1.55\times10^{-16}$ & 0.200 & $2.20\times10^{-3}$\\
\bottomrule
\end{tabular}
\end{table}

\FloatBarrier
\subsubsection{GPU throughput}
\label{sec:gpu_throughput}

Computational performance is quantified in million lattice updates per second,
\begin{equation}
    \mathrm{MLUPS}_{\mathrm{global}}
    =
    \frac{N_{\mathrm{sites}}\,N_{\mathrm{steps}}}
         {10^6\,t_{\mathrm{elapsed}}},
    \label{eq:gpu_throughput}
\end{equation}
where $N_{\mathrm{sites}}$ is the total number of fluid sites across all participating GPUs and $t_{\mathrm{elapsed}}$ measures the synchronized advance and communication kernels, excluding separately timed diagnostics and file output. Table~\ref{tab:gpu_throughput} reports medians and interquartile ranges of the global rate $\mathcal R$ over $5\leq\hat t\leq33.5$ on NVIDIA A100 GPUs, using two devices at $N_r=108$ and four devices at $N_r=148$. Throughput remains nearly constant after startup across all regimes (Fig.~\ref{fig:health_performance}(d)).

\begin{table}[htbp]
\centering\small
\caption{Global advance-kernel throughput over $5\leq\hat t\leq33.5$ on NVIDIA A100 GPUs (median and interquartile range across all participating devices). The final column $t_{\Delta\hat t=1}$ gives the wall-clock advance time per nondimensional time unit based on the median rate and each grid's time-step scaling, excluding separately timed diagnostics and file output.}\label{tab:gpu_throughput}
\begin{tabular}{@{}lrrrr@{}}
\toprule
Case & $N_{\rm GPU}$ & $\mathcal R$ (MLUPS) & IQR (MLUPS) & $t_{\Delta\hat t=1}$ (s)\\
\midrule
$\mathrm{U}_{\mathrm{NC}}^{108}$ & 2 & 920.6 & 920.5--920.7 & 151.8\\
$\mathrm{U}_{\mathrm{NC}}^{148}$ & 4 & 1891.9 & 1891.3--1892.5 & 259.8\\
$\mathrm{S}_{\mathrm{H}}^{108}$ & 2 & 239.4 & 239.4--239.4 & 871.0\\
$\mathrm{S}_{\mathrm{H}}^{148}$ & 4 & 497.5 & 497.5--497.5 & 1474.6\\
$\mathrm{U}_{\mathrm{H}}^{108}$ & 2 & 245.2 & 245.2--245.2 & 569.8\\
$\mathrm{U}_{\mathrm{H}}^{148}$ & 4 & 512.3 & 512.3--512.3 & 959.4\\
\bottomrule
\end{tabular}
\end{table}

The uniform NC solver sustains $920.6$ and $1891.9$ MLUPS on two and four GPUs, respectively (nearly two billion site updates per second on $191.7$ million fluid sites), whereas the wall-clustered hybrid solver sustains $239.4$ and $497.5$ MLUPS. Comparing the matched-correction runs isolates the overhead of the stretched mapping from the overhead of the hybrid correction itself: $\mathrm{U}_{\mathrm{H}}$ sustains $245.2$ and $512.3$ MLUPS at $N_r=108$ and $148$, so the stretched-grid advance time per lattice update is only $2.4\%$ and $3.0\%$ higher than uniform H. Most of the per-update throughput gap between $\mathrm{U}_{\mathrm{NC}}$ and $\mathrm{S}_{\mathrm{H}}$ (a factor of $3.75$ at r108 and $3.69$ at r148 on uniform grids) therefore arises from evaluating the finite-difference defect divergence and hybrid correction terms. In addition, the stretched lattice-unit gauge ($d_{\rm lu}=N_r/(1-a)$) requires $1/(1-a)\approx 1.493$ times as many lattice steps per nondimensional time unit $\hat t$, increasing the wall-clock advance time per unit $\hat t$ by factors of $1.53$ and $1.54$ relative to $\mathrm{U}_{\mathrm{H}}$.

\FloatBarrier
\subsection{Stretch-dependent wall modes and nonlinear blow-up}
\label{sec:wall_modes}

\begin{figure}[htbp]\centering
\includegraphics[width=.98\linewidth]{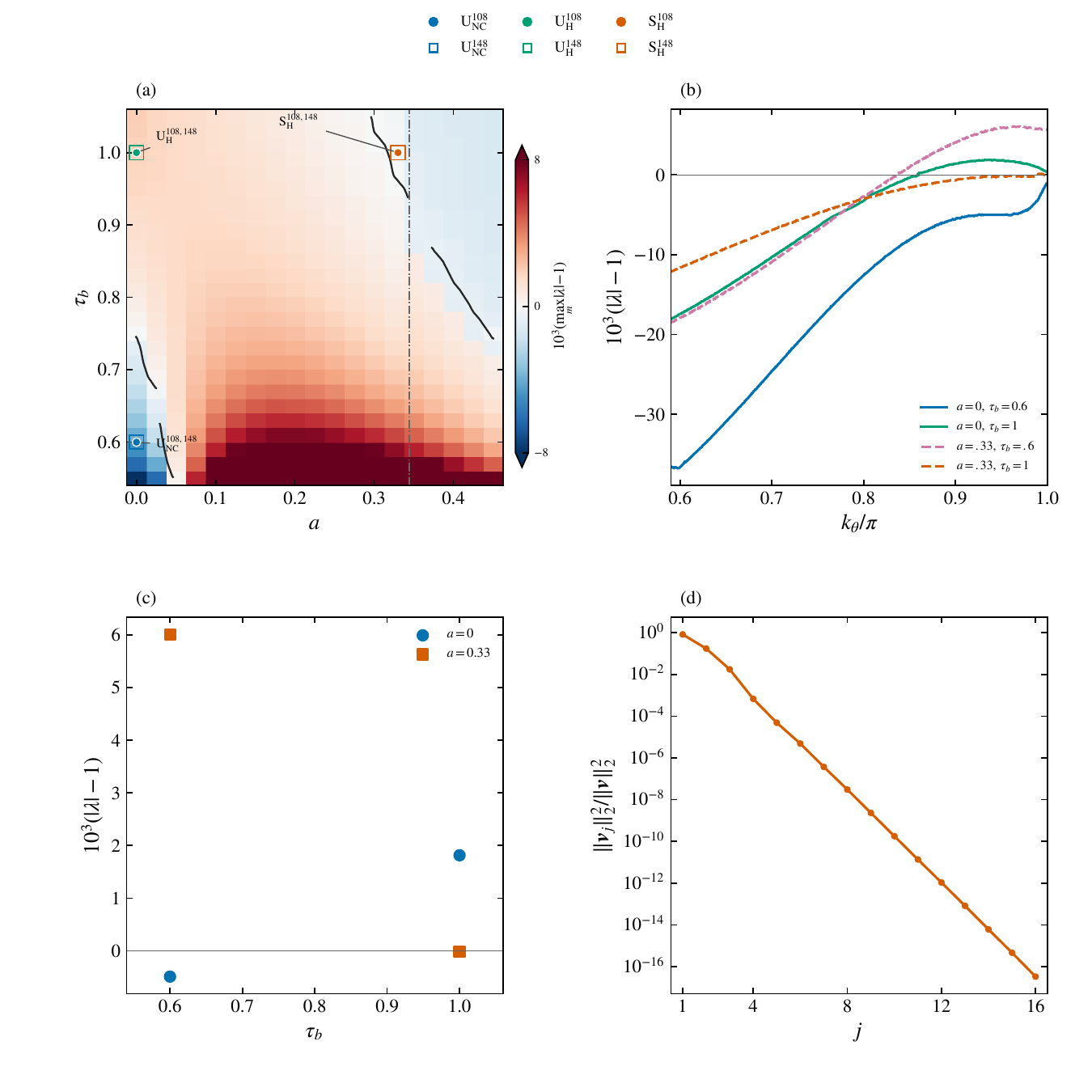}
\caption{Frozen-base wall-mode eigenvalue analysis at $N_r=108$ with $R_D=C_s=0$. (a) Spectral excess $10^3(\max_m|\lambda|-1)$ across $(a,\tau_b)$, with the color scale clipped to $[-8,8]$; solid black curves mark neutrality ($|\lambda|=1$) and the dash-dot line marks the conditioning limit. Markers place all six nonlinear simulations on the parameter plane (each r108/r148 pair shares one location). (b) Near-grid-scale azimuthal wall branches for the four cases in Table~\ref{tab:modes}. (c) Peak eigenvalue magnitudes at $a=0$ and $a=0.33$. (d) Radial squared-norm decay of the unstable inner-wall mode at $(a=0.33,\tau_b=0.6)$.}\label{fig:spectrum}
\end{figure}

To understand why stretched and uniform grids require different bulk relaxation times, we analyze the frozen-base eigenvalue problem defined in Eqs.~\eqref{eq:linearization}--\eqref{eq:eigenproblem} across the $(a,\tau_b)$ parameter plane at $N_r=108$ with $R_D=C_s=0$. Figure~\ref{fig:spectrum} and Table~\ref{tab:modes} summarize the resulting wall-mode spectrum.

\begin{table}[htbp]\centering
\caption{Frozen-base wall-mode eigenvalues at $N_r=108$ with $R_D=C_s=0$ for the four $(a,\tau_b)$ corner combinations. ``Below unity'' refers to the searched near-wall branch.}\label{tab:modes}
\begin{tabular}{rrrr}
\toprule $a$ & $\tau_b$ & $|\lambda|$ & Branch behavior\\\midrule
0&0.6&0.999510&Below unity\\
0&1.0&1.001815&Growing\\
0.33&0.6&1.006011&Growing\\
0.33&1.0&0.999980&Near-neutral, below unity\\\bottomrule
\end{tabular}
\end{table}

The spectral map in Fig.~\ref{fig:spectrum}(a) shows a non-monotonic dependence of wall-mode growth on grid stretching $a$ and bulk relaxation time $\tau_b$. On the uniform grid ($a=0$), the dominant azimuthal wall branch is damped at $\tau_b=0.6$ ($|\lambda|=0.999510$) and becomes unstable at $\tau_b=1$ ($|\lambda|=1.001815$), crossing neutrality at $\tau_{b,c}=0.74670$. At $a=0.33$, this ordering reverses: $\tau_b=0.6$ yields rapid growth ($|\lambda|=1.006011$), whereas $\tau_b=1$ lies inside the damped region ($|\lambda|=0.999980$), crossing neutrality at $\tau_{b,c}=0.95362$. Along the fixed line $\tau_b=0.6$, instability already appears once stretching exceeds $a_c=0.04096$. Thus, lowering $\tau_b$ is not a mesh-independent stabilization rule; viable operating parameters reside in distinct islands of the $(a,\tau_b)$ plane bounded by the neutral curves and the stretching conditioning limit (dash-dot line near $a\approx 0.345$).

Inspecting the eigenvector of the growing stretched mode at $(a=0.33,\tau_b=0.6)$ clarifies its physical origin. The most unstable Fourier mode $(m,n)=(493,0)$ has a wavelength of $2.069$ azimuthal cells (near the Nyquist grid scale, Fig.~\ref{fig:spectrum}(b)) and an e-folding time of $166.85$ lattice steps ($\Delta\hat t\simeq 0.05976$). As shown in Fig.~\ref{fig:spectrum}(d), $98.24\%$ of its squared population-vector norm is confined to the first two fluid cells adjacent to the moving inner cylinder, decaying exponentially by more than $16$ orders of magnitude across the next $14$ cells. This confirms that the instability is a localized grid-scale numerical inner-wall mode rather than a physical hydrodynamic instability. Numerical verification gives an eigenpair residual of $3.2\times10^{-16}$, and the linearized operator agrees with finite-difference checks to $4.1\times10^{-11}$.

Plotting all six nonlinear simulations onto Fig.~\ref{fig:spectrum}(a) shows clear qualitative alignment with the modal stability map: both production pairs ($\mathrm{U}_{\mathrm{NC}}^{108,148}$ at $(a=0,\tau_b=0.6)$ and $\mathrm{S}_{\mathrm{H}}^{108,148}$ at $(a=0.33,\tau_b=1)$) sit inside blue damped regions and complete $\hat t=75$ without numerical growth, whereas the auxiliary uniform-hybrid pair $\mathrm{U}_{\mathrm{H}}^{108,148}$ at $(a=0,\tau_b=1)$ sits inside the red unstable region.

\begin{figure}[htbp]\centering
\includegraphics[width=.94\linewidth]{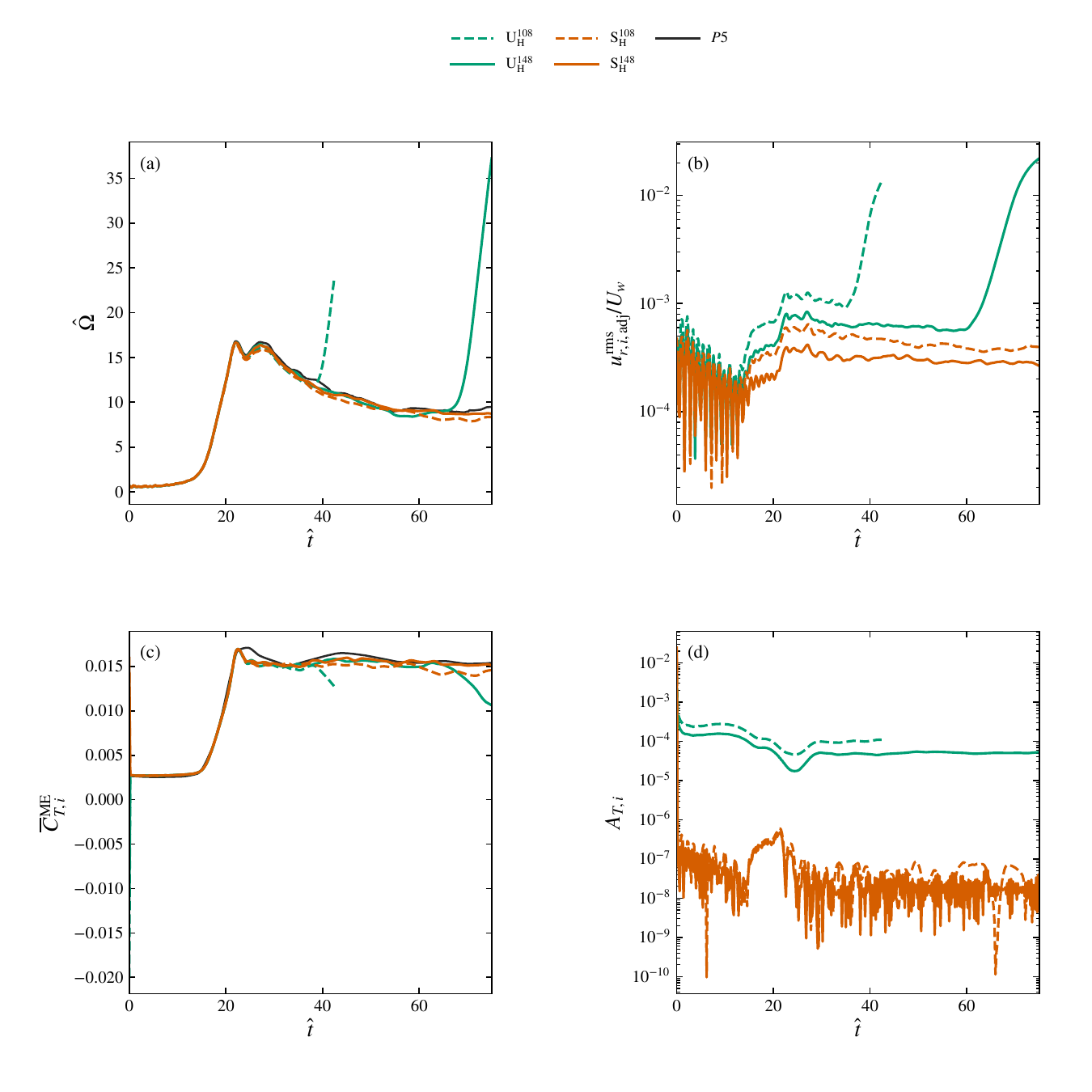}
\caption{Nonlinear trajectories at $\tau_b=1$ with the hybrid correction active, comparing the uniform grids ($\mathrm{U}_{\mathrm{H}}^{108,148}$, lying in the unstable region of Fig.~\ref{fig:spectrum}(a)) against the wall-clustered grids ($\mathrm{S}_{\mathrm{H}}^{108,148}$, lying in the damped region): (a) global enstrophy; (b) normalized inner-wall-adjacent radial-velocity RMS; (c) two-step inner momentum-exchange torque; (d) inner torque half-difference. The $\mathrm{U}_{\mathrm{H}}^{108}$ simulation terminates at $\hat t=42.386$ following inner-wall blow-up, and $\mathrm{U}_{\mathrm{H}}^{148}$ diverges after $\hat t\approx 60$.}\label{fig:wall_pair}
\end{figure}

Figure~\ref{fig:wall_pair} shows the direct nonlinear consequence at $\tau_b=1$ with the hybrid stress correction active in all four curves. Despite using the exact same hybrid correction and bulk relaxation time as $\mathrm{S}_{\mathrm{H}}$, both uniform-hybrid simulations develop an inner-wall blow-up: $\mathrm{U}_{\mathrm{H}}^{108}$ diverges rapidly and terminates at $\hat t=42.386$ ($\hat\Omega=23.71$), while $\mathrm{U}_{\mathrm{H}}^{148}$ remains bounded through transition but develops strong inner-wall growth starting near $\hat t=60$, reaching $\hat\Omega=37.21$ by $\hat t=75$. In both cases, the surge appears simultaneously in global enstrophy (Fig.~\ref{fig:wall_pair}(a)), inner-wall-adjacent radial-velocity RMS (Fig.~\ref{fig:wall_pair}(b)), and inner-wall torque departure (Fig.~\ref{fig:wall_pair}(c)), mirroring the inner-wall localization of the linear mode in Fig.~\ref{fig:spectrum}(d). Prior to blow-up ($33.5\leq\hat t\leq50$ at $N_r=148$), $\mathrm{U}_{\mathrm{H}}^{148}$ and $\mathrm{S}_{\mathrm{H}}^{148}$ agree to within $-0.058\%$ in mean global enstrophy, while the consecutive-step torque half-difference $A_{T,i}$ in panel (d) ($4.86\times10^{-5}$, or $0.314\%$ of mean torque on $\mathrm{U}_{\mathrm{H}}^{148}$, versus $2.23\times10^{-8}$ on $\mathrm{S}_{\mathrm{H}}^{148}$) remains a small oscillatory component.

Two important conclusions follow from Figs.~\ref{fig:spectrum} and \ref{fig:wall_pair}. First, the hybrid stress correction does not act as a general stabilizing mechanism: $\mathrm{U}_{\mathrm{H}}$ blows up at $(a=0,\tau_b=1)$ even with the hybrid correction active, whereas $\mathrm{U}_{\mathrm{NC}}$ runs cleanly to $\hat t=75$ at $(a=0,\tau_b=0.6)$ with no correction at all. Second, while the frozen-base eigenvalue problem excludes $R_D$ and $C_s$ and linearizes around a stationary laminar profile (so its eigenvalues cannot be equated quantitatively with the nonlinear turbulent growth rate), the resulting $(a,\tau_b)$ stability map accurately discriminates between the viable and diverging parameter combinations observed in full three-dimensional simulations. Conducting a frozen-base modal survey before selecting $(a,\tau_b)$ therefore provides a practical screening tool when configuring smoothly stretched curvilinear grids.

\FloatBarrier
\subsection{Sensitivity to bulk relaxation and moving-wall evaluation}\label{sec:sensitivity}

\begin{figure}[htbp]\centering
\includegraphics[width=.94\linewidth]{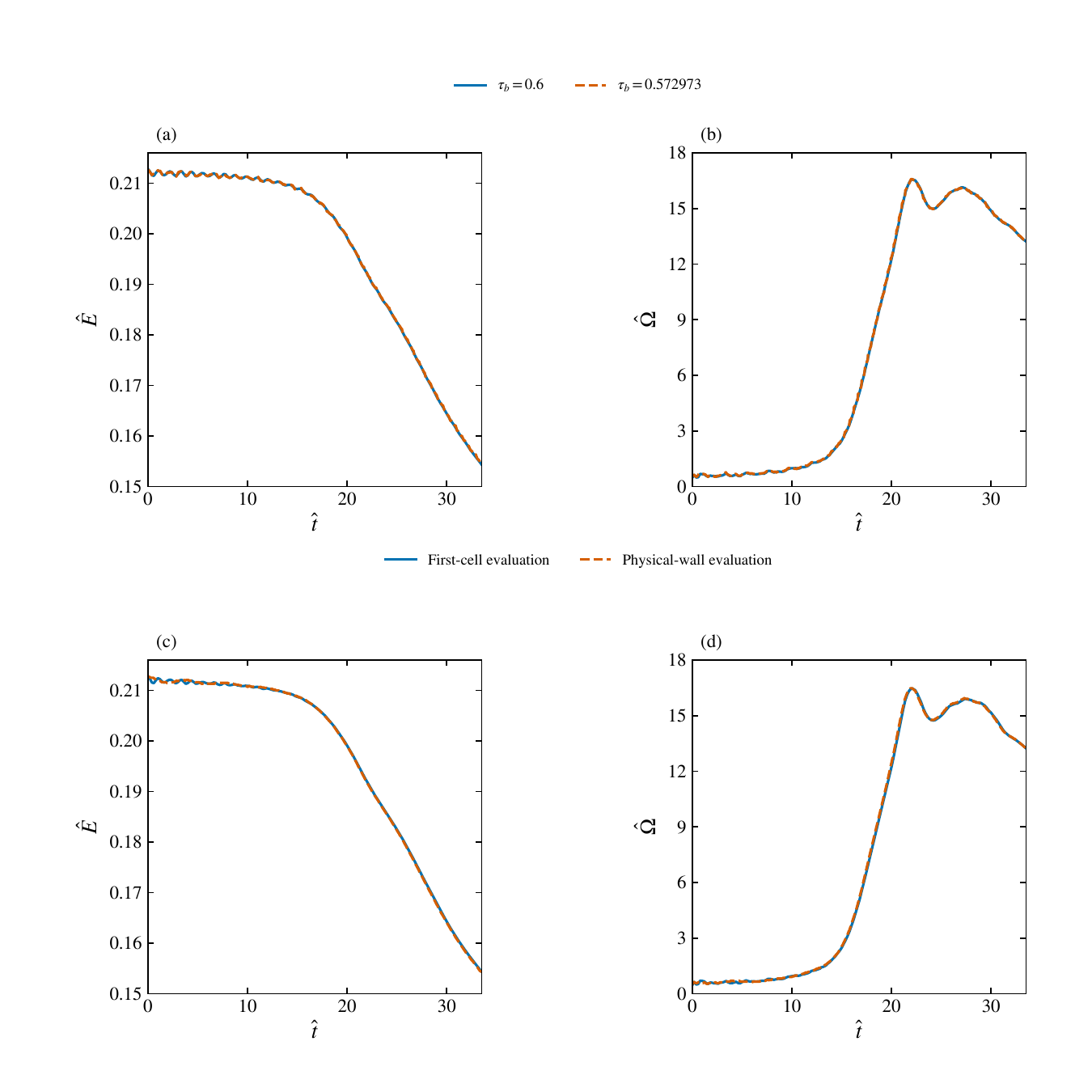}
\caption{Sensitivity checks at $N_r=108$ over $0\leq\hat t\leq33.5$: (a,b) uniform NC with $\tau_b=0.6$ versus $\tau_b=0.572972973$ (matching the r148 bulk-to-shear ratio); (c,d) stretched H with first-cell versus physical-wall evaluation of the moving-wall odd-equilibrium increment. Energy is shown in (a,c) and enstrophy in (b,d), using Eq.~\eqref{eq:diagnostics}.}\label{fig:sensitivity}
\end{figure}

Two additional sensitivity checks at $N_r=108$ test whether modest implementation choices influence the transition histories through $\hat t=33.5$ (Fig.~\ref{fig:sensitivity}). First, in the uniform NC configuration ($\nu=U_wN_r/\Rey=0.0015588457$), reducing $\tau_b$ from $0.6$ to $0.572972973$ matches the r148 nominal bulk-to-shear ratio $\mathcal R_b=c_s^2(\tau_b-1/2)/\nu=15.6041$ (where $\nu=0.0021361960$), compared with the baseline r108 ratio of $21.3833$. In the stress convention of Eq.~\eqref{eq:viscosities}, the physical viscosity ratio is $\nu_b/\nu=(2/3)\mathcal R_b$ (distinct from the value $\mathcal R_b=24.056$ used in the independent comparison of Section~\ref{sec:cartesian}). Second, in the stretched H configuration ($a=0.33$, $\tau_b=1$), we evaluate $J$, $g^{-1}$, and $U_w^\theta=U_w/h_\theta$ in the moving-wall odd-equilibrium increment of Eq.~\eqref{eq:wall} together at the physical wall surface rather than at the adjacent first fluid cell.

As shown in Fig.~\ref{fig:sensitivity}, both global energy and the principal transition-enstrophy landmarks overlap closely through $\hat t=33.5$ under either modification. Only the early low-enstrophy transient exhibits slight sensitivity to the moving-wall evaluation point. Appendix~\ref{app:wall_evaluation} shows analytically that for this orthogonal mapping, shifting all wall-increment metric factors consistently from the first fluid cell to the physical wall alters the increment by only $2.08\times10^{-4}$ at r108 ($1.11\times10^{-4}$ at r148), explaining the close agreement observed over the transition window.

\FloatBarrier

\subsection{Comparison with Cartesian curved-wall treatments}
\label{sec:cartesian}

We next compare the uniform body-fitted curvilinear formulation against Cartesian D3Q27 cumulant simulations of the same Taylor--Couette problem. Whereas the curvilinear grid aligns with both cylinder surfaces, the Cartesian lattice is intersected by the curved walls and reconstructs missing incoming populations through linkwise curved-wall closures. We first evaluate accuracy against the $P5$ DNS reference at matched radial cells per gap using the production Cartesian closure, and then examine a four-resolution refinement sequence for the Cartesian Filippova--H\"anel/Mei--Luo--Shyy (FH/MLS) wall treatment.

The curvilinear and Cartesian calculations in this section were obtained using an independent implementation of the metric-Gaussian formulation~\cite{sawafsubmitted} and a separate Cartesian D3Q27 cumulant solver. They are distinct from the four production runs of Table~\ref{tab:runs}, and several settings differ from Sections~\ref{sec:method} and~\ref{sec:production}:
\begin{itemize}
\item energy and enstrophy are \emph{unweighted} (the constant-density form of Wang--Jourdan Eqs.~31--32, $\hat E=\sum J|\bm u|^2/(U_w^2\sum J)$ and its vorticity analog, corresponding to the incompressible integrands of their Eqs.~23--24), and vorticity is evaluated with a sixth-order centered curl on both the curvilinear and Cartesian grids;
\item the radial grid is uniform ($a=0$) and $N$ counts radial lattice rows \emph{including} two solid wall rows, giving $N-2$ fluid intervals across the gap (46, 70, 106, and 146) rather than $N$; the grids are $N_\theta\times N\times N_z=453\times48\times302$, $680\times72\times452$, $1020\times108\times678$, and $1400\times148\times932$;
\item no diagonal third-moment defect correction is applied, while the nonequilibrium viscous connection is included;
\item the bulk relaxation time is set on every grid from a fixed nominal ratio $c_s^2(\tau_b-\tfrac12)/\nu=24.056$ (physical $\nu_b/\nu=16.04$ in the convention of Eq.~\eqref{eq:viscosities}), yielding $\tau_b=0.550$, $0.575$, $0.6125$, and $0.654$ at $N=48$, $72$, $108$, and $148$ on both the curvilinear and Cartesian solvers;
\item precision is fp64 at $N=48,72,108$; at $N=148$, the curvilinear solver stores only the reference-subtracted perturbation $\delta$ in fp32 while retaining fp64 for all other fields.
\end{itemize}

\begin{figure}[htbp]\centering
\includegraphics[width=.96\linewidth]{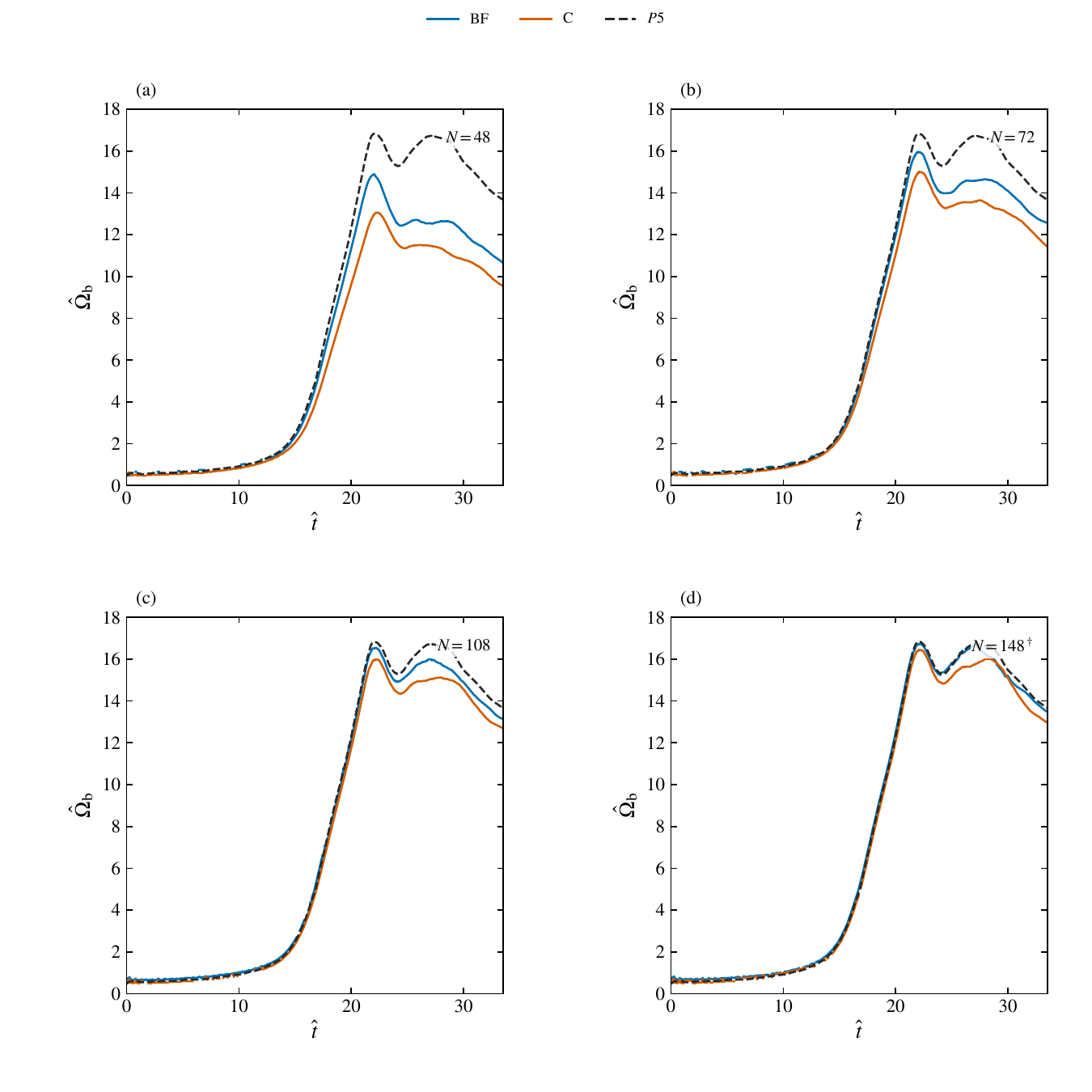}
\caption{Enstrophy in the independent curvilinear--Cartesian comparison at nominal resolutions (a) $N=48$, (b) $72$, (c) $108$, and (d) $148^\dagger$. Blue curves (BF) denote the uniform body-fitted curvilinear solver ($N-2$ fluid intervals), orange curves (C) the Cartesian solver with the production closure (Mei--Shyy--Yu--Luo for $q\geq1/2$, Mei--Luo--Shyy for $q<1/2$, with ring mass restitution), and dashed black curves ($P5$) the DNS reference~\cite{wang2021}. All curves use unweighted integrals and a sixth-order centered curl; the four checkpoint times are $\hat t=22.058$, $24.016$, $27.2$, and $33.5$ (the right edge of each panel). Panel (d) uses the reduced-precision storage noted in Table~\ref{tab:cart_errors}.}\label{fig:cart108}
\end{figure}

The Cartesian solver employs a uniform mesh ($h=1$), cut-cell circular walls, the same cumulant collision operator, Skordos barred-population storage, and two-buffer pull streaming. Its production wall closure (Fig.~\ref{fig:cart108} and Table~\ref{tab:cart_errors}) is linkwise: the Mei--Shyy--Yu--Luo form for wall-link fractions $q\geq1/2$ and the Mei--Luo--Shyy small-$q$ form (their Eq.~31) for $q<1/2$, with the interpolation coefficient $\chi$ built from the shear relaxation rate. Both Cartesian closures in this section include the ring mass restitution described below. At wall-adjacent nodes, the enstrophy diagnostic evaluates a ghost velocity extension through the Dirichlet wall value rather than zero velocity in solid cells.

The two solvers are matched by radial cells per gap rather than by the nominal label $N$: the Cartesian gap in lattice units ($d_{\rm cart}=45.996$, $70.028$, $105.997$, and $145.945$) matches the $N-2$ curvilinear fluid intervals to within $4\times10^{-4}$ relative difference. Other parameters differ slightly: the Cartesian axial resolution is coarser by $4.50\%$, $2.73\%$, $1.80\%$, and $1.64\%$, its $\tau_s-\tfrac12$ is smaller by $4.18\%$, $2.74\%$, $1.85\%$, and $1.39\%$, and its fluid node count is $0.915$, $0.945$, and $0.962$ times the curvilinear count at $N=48$, $72$, and $108$.

\begin{figure}[htbp]\centering
\includegraphics[width=.96\linewidth]{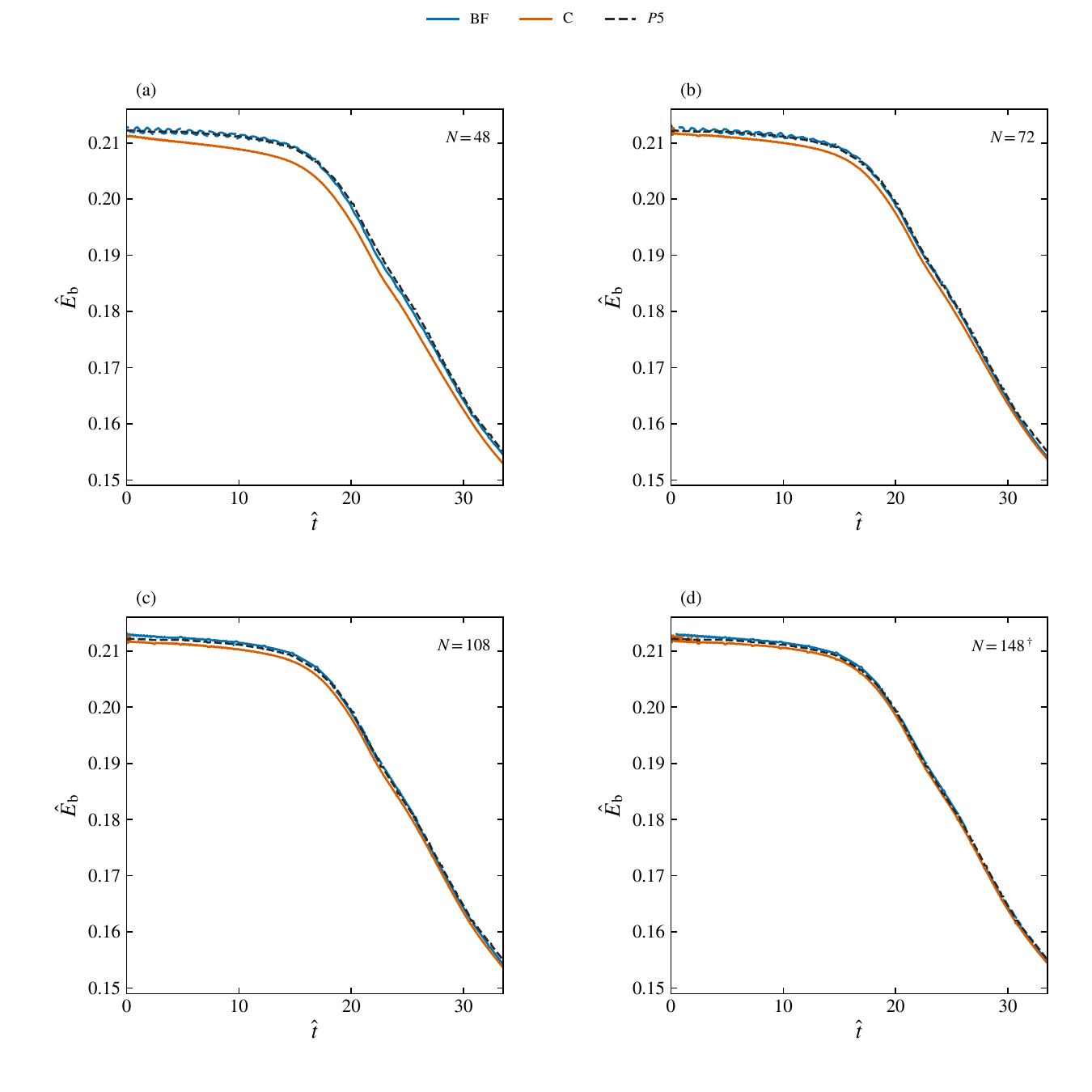}
\caption{Kinetic energy for the same independent calculations and panel layout as Fig.~\ref{fig:cart108}.}\label{fig:cart_energy}
\end{figure}

Figures~\ref{fig:cart108} and \ref{fig:cart_energy} compare the curvilinear and Cartesian enstrophy and energy histories against the $P5$ DNS reference across all four resolutions. At nominal resolution $N=108$ (Fig.~\ref{fig:cart108}(c)), both methods capture the disturbance amplification and two-peak enstrophy evolution, while the body-fitted curvilinear solver tracks the reference more closely throughout transition: its enstrophy errors at the first maximum, intervening minimum, and second maximum are $-1.69\%$, $-2.44\%$, and $-4.42\%$, compared with $-5.12\%$, $-5.70\%$, and $-10.07\%$ for the Cartesian solver. The corresponding four-checkpoint energy errors are $-0.05\%$, $+0.19\%$, $-0.10\%$, and $-0.52\%$ for the curvilinear run, against $-0.67\%$, $-0.52\%$, $-0.69\%$, and $-0.84\%$ for the Cartesian run. Because these curvilinear results use the unweighted sixth-order diagnostic, $106$ fluid intervals, and $\tau_b=0.6125$, they differ slightly from the Table~\ref{tab:runs} production run on $1020\times108\times678$ ($108$ fluid intervals, density-weighted fourth-order curl, $\tau_b=0.6$) and should not be compared directly to better than roughly $1\%$ in enstrophy.

Table~\ref{tab:cart_errors} summarizes the four-checkpoint RMS relative errors (computed over the four signed checkpoint errors at $\hat t=22.058$, $24.016$, $27.2$, and $33.5$) across all four resolutions. The curvilinear method achieves lower energy and enstrophy errors at every level. Over the three double-precision resolutions ($N=48,72,108$), the curvilinear enstrophy RMS error drops from $19.79\%$ to $9.04\%$ and $3.28\%$, compared with $27.44\%$, $14.91\%$, and $7.26\%$ for the Cartesian solver; the Cartesian-to-curvilinear error ratio accordingly grows from $1.39$ to $1.65$ and $2.21$ under refinement. The mean implied convergence order of the enstrophy error over the double-precision sequence is $2.22$ for the curvilinear solver versus $1.66$ for the Cartesian solver, and at $N=108$ the energy RMS error drops from $0.69\%$ to $0.28\%$. This advantage is not specific to a single Cartesian boundary closure: at $N=108$, replacing the $q\geq1/2$ branch by Filippova--H\"anel or replacing the $q<1/2$ branch by Bouzidi--Firdaouss--Lallemand gives Cartesian enstrophy RMS errors of $7.17\%$ and $6.83\%$, respectively (against $7.26\%$ for the production closure), leaving all three closures between $2.08$ and $2.21$ times the curvilinear error.

\begin{table}[htbp]
    \centering
    \caption{Four-checkpoint RMS relative errors for the independent uniform curvilinear and Cartesian calculations. Resolutions $N=48,72,108$ use fp64; $N=148^\dagger$ uses fp32 barred populations (Cartesian) and an fp32 perturbation field $\delta$ with fp64 reconstruction (curvilinear). All diagnostics are unweighted with a sixth-order curl, and $N$ counts curvilinear radial rows ($N-2$ fluid intervals matched to the Cartesian gap in lattice units).}
    \label{tab:cart_errors}
    \begin{tabular}{@{}rrrrr@{}}
        \toprule
        & \multicolumn{2}{c}{Energy error (\%)}
        & \multicolumn{2}{c}{Enstrophy error (\%)} \\
        \cmidrule(lr){2-3}
        \cmidrule(l){4-5}
        $N$ & Curvilinear & Cartesian & Curvilinear & Cartesian \\
        \midrule
        48  & 0.48 & 1.67 & 19.79 & 27.44 \\
        72  & 0.40 & 0.86 & 9.04  & 14.91 \\
        108 & 0.28 & 0.69 & 3.28  & 7.26  \\
        $148^\dagger$ & 0.17 & 0.36 & 0.76 & 4.30 \\
        \bottomrule
    \end{tabular}
\end{table}

The primary accuracy comparison rests on the double-precision runs at $N=48,72,108$. At $N=148$, a full double-precision Cartesian run would require $129$\,GiB of population storage, exceeding a single 80\,GB GPU, so the Cartesian solver stores barred populations in fp32 while the curvilinear solver stores only the perturbation $\delta$ in fp32. In precision verification at $N=48$ against fp64, the Cartesian fp32 build exceeded the preset precision gate at $\hat t=33.5$ by factors of $1.35$ (energy) and $2.5$ (enstrophy), although that rounding contribution remains only about $5\%$ of the total Cartesian energy discrepancy and $2\%$ of its enstrophy discrepancy at that resolution; by contrast, the mixed-precision curvilinear build satisfied its gate with $\max|\Delta\hat E/\hat E|=3.5\times10^{-5}$. The $N=148^\dagger$ row is therefore reported as supplementary evidence, where the curvilinear enstrophy RMS reaches $0.76\%$ versus $4.30\%$ for the Cartesian solver.

\begin{figure}[htbp]\centering
\includegraphics[width=.96\linewidth]{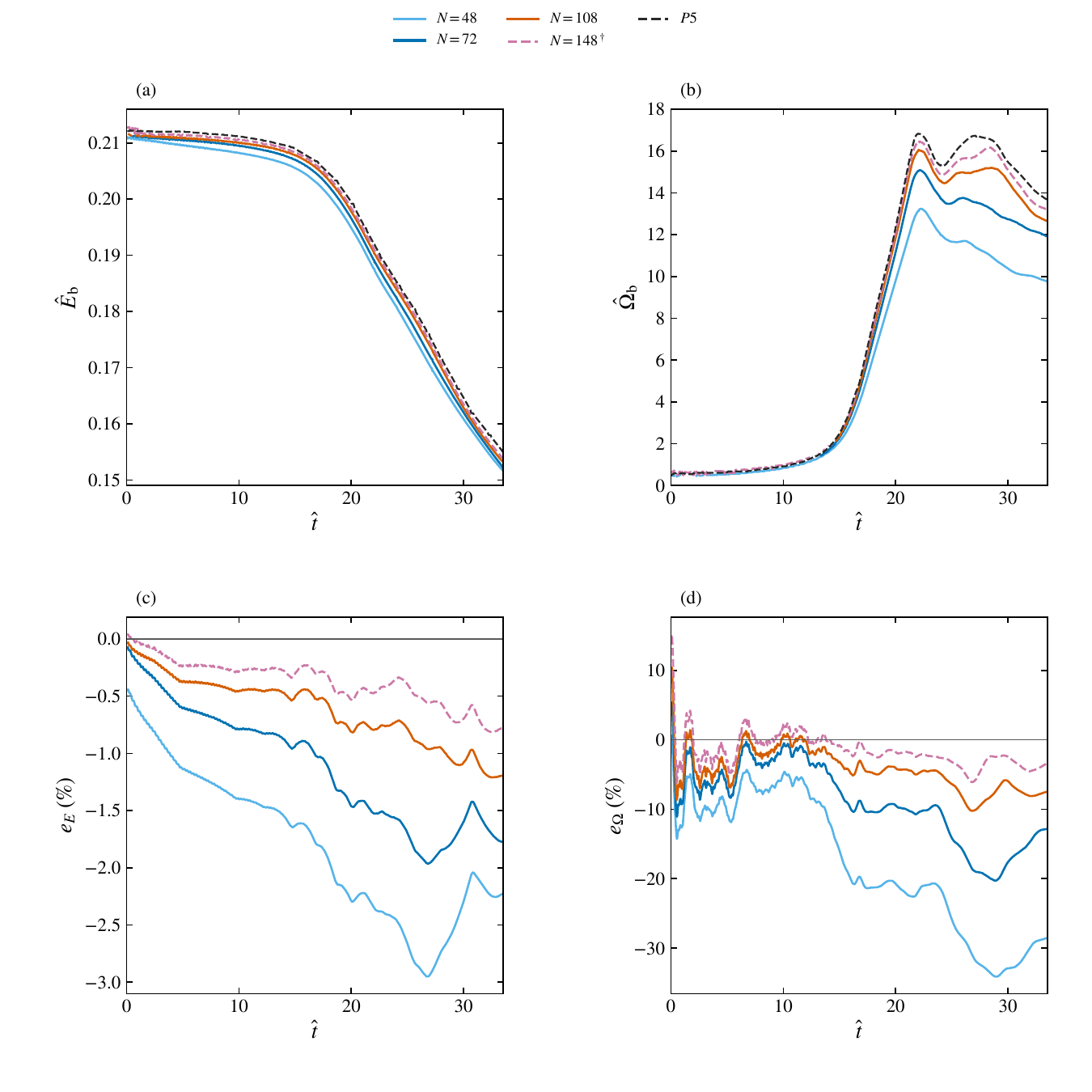}
\caption{Cartesian FH/MLS refinement sequence over $0\leq\hat t\leq33.5$: (a) kinetic energy; (b) enstrophy; (c,d) signed relative energy and enstrophy errors averaged over $0.4\hat t$. Resolutions $N=48,72,108$ use fp64; $N=148^\dagger$ uses fp32 population storage.}\label{fig:fhmls}
\end{figure}

We also examine the Cartesian FH/MLS refinement sequence~\cite{filippova1998,mei1999,yu2003} in Fig.~\ref{fig:fhmls} and Table~\ref{tab:fh_errors}. Using the same Cartesian solver and settings as Fig.~\ref{fig:cart108}, this closure differs only in the $q\geq1/2$ branch, pairing Eq.~(30a) of Filippova and H\"anel ($q\geq1/2$) with Eq.~(31) of Mei, Luo and Shyy ($q<1/2$, covering roughly $47\%$ of boundary links) as in Ref.~\cite{yu2003} (\S4.2):
\begin{equation}
 (\bm u_{bf},\chi)=
 \begin{cases}
 (((q-1)\bm u_f+\bm u_w)/q,\ (2q-1)/\tau_s),&q\geq1/2,\\
 (\bm u_{ff},\ (2q-1)/(\tau_s-2)),&q<1/2,
 \end{cases}
 \label{eq:fhmls}
\end{equation}
where $\bm u_{ff}$ is the next interior-fluid velocity. The interpolation coefficient $\chi$ is used without clamping and built solely from the shear relaxation rate (transferred from single-relaxation-time LBM to the cumulant collision without bulk or higher-order rates entering $\chi$), using the node's own post-collision density and a second-order boundary equilibrium.

Refining the Cartesian FH/MLS mesh reduces the enstrophy RMS error monotonically from $26.334\%$ at $N=48$ to $13.661\%$, $7.168\%$, and $3.781\%$ at $N=72,108,148^\dagger$ (falling by a nearly constant factor of $1.93$, $1.91$, and $1.90$ per refinement step), while the energy RMS error drops from $2.501\%$ to $1.722\%$, $0.943\%$, and $0.550\%$. Every checkpoint error in this sequence is negative, approaching the DNS reference from below. Compared with the uniform curvilinear values in Table~\ref{tab:cart_errors}, the double-precision FH/MLS energy error is $3.3$--$5.2$ times larger and its enstrophy error is $1.3$--$2.2$ times larger. Visually comparing Figs.~\ref{fig:cart108} and~\ref{fig:fhmls} also shows that the second enstrophy maximum is broadened on the coarser FH/MLS meshes ($N=48,72$) and remains less distinct than in the body-fitted curvilinear solution at $N=108$ (no common peak-detection algorithm was applied across these independent histories, so timing differences are not quantified here).

\begin{table}[htbp]\centering
\caption{Four-checkpoint RMS relative errors for the Cartesian FH/MLS refinement sequence. Resolutions $N=48,72,108$ use double precision; $N=148^\dagger$ uses single-precision population storage.}\label{tab:fh_errors}
\begin{tabular}{rrr}\toprule
$N$ & $\varepsilon_{E,\rm rms}$ (\%) & $\varepsilon_{\Omega,\rm rms}$ (\%)\\\midrule
48&2.501&26.334\\72&1.722&13.661\\108&0.943&7.168\\148$^\dagger$&0.550&3.781\\\bottomrule
\end{tabular}
\end{table}

Mass conservation highlights a further practical difference between the two wall treatments. On the body-fitted curvilinear lattice, the paired reflection update in Eq.~\eqref{eq:wall} is strictly mass-neutral (Appendix~\ref{app:mass}): in the fp64 curvilinear runs of this section, $|\Delta M/M_0|$ remains identically zero (and floors at $1.7\times10^{-11}$ in the mixed-precision $N=148$ run due to fp32 storage of $\delta$), while the six production and auxiliary runs in Table~\ref{tab:mass} remain below $1.12\times10^{-15}$ without any restoration step. By contrast, neither Cartesian curved-wall closure is mass-neutral, because the zeroth moment of the interpolated incoming population does not balance the outgoing population across cut links. On laminar Taylor--Couette flow at $N=48$ without correction, the production Cartesian closure drifts to a relative mass change of $-6.0\times10^{-5}$ after $20\,000$ steps ($\hat t\approx25$). To enforce mass balance in all Cartesian results above, a ring-based restitution step is added: the per-link mass residual (reconstructed minus streamed population) is summed separately around the inner and outer cylinder rings (which also cancels a standing mass current from the moving wall roughly $1.6\times10^5$ times larger than the net leak), divided by the ring node count, and restored multiplicatively on the non-rest barred populations $\bar f_k=f_k-w_k$:
\begin{equation}
 \bar f_k\leftarrow(1-\varepsilon_M)\bar f_k-\varepsilon_Mw_k,
 \qquad k\ne0.
 \label{eq:massfix}
\end{equation}
This restitution reduces the laminar relative mass drift to $4.4\times10^{-15}$ at about $2\%$ additional runtime cost, though rescaling moving populations does not preserve local momentum and the global ring reduction is not bit-identical across GPU partitionings.

\FloatBarrier

Overall, the body-fitted curvilinear formulation combines smaller transition checkpoint errors and higher apparent convergence order with direct, restitution-free mass conservation, illustrating the advantage of representing curved geometry within the kinetic formulation while preserving exact streaming on the computational lattice.

\section{Conclusion}
\label{sec:conclusion}

We have extended the exact-streaming metric-Gaussian curvilinear D3Q27 cumulant lattice Boltzmann method to smoothly wall-clustered grids through a two-rate hybrid diagonal third-moment stress correction and a frozen-base spectral wall-mode stability analysis, and evaluated both uniform and wall-clustered formulations on three-dimensional Taylor--Couette transition at $\Rey=4000$.

On uniform curvilinear grids, mesh refinement brings the solver into close agreement with the high-order $P5$ DNS reference of Wang and Jourdan~\cite{wang2021}. At $N_r=148$, the uniform solution reproduces the first maximum, intervening minimum, and second maximum of global enstrophy within $0.3\%$ in amplitude, with four-checkpoint RMS discrepancies of $0.79\%$ in enstrophy and $0.17\%$ in kinetic energy, while capturing the transitional flow structures and inner-wall torque within the $5\%$ comparison band. Across an independent four-resolution comparison at matched radial gap resolution, the body-fitted curvilinear formulation consistently yields smaller energy and enstrophy errors than Cartesian curved-wall LBM closures ($2.08$--$2.21$ times smaller enstrophy error at $N=108$ across three closures, with higher implied convergence order) while conserving global mass to round-off accuracy without a mass-restoration step.

On smoothly wall-clustered grids ($a=0.33$), separating the conservative transport divergence of the diagonal third-moment defect into a metric-isotropic source term and a metric-deviatoric collision shift with zero net normal wall flux preserves the laminar evolution, transition onset, and full trajectory through $\hat t=75$ without disrupting the curvilinear formulation. The modestly lower transition enstrophy peaks ($0.86\%$--$2.05\%$ below the DNS reference at $N_r=148$, four-checkpoint RMS $1.49\%$) reflect the $33\%$ wider mid-gap radial spacing in a gap filled with evolving vortices and shear layers rather than a passive free stream; in the turbulent decay beyond $\hat t=33.5$, the stretched and uniform trajectories exhibit comparable behavior. While wall clustering yields smaller consecutive-step torque half-differences and lower first-cell radial-velocity RMS (sampled closer to the wall), mean momentum-exchange torque errors remain comparable on both grids ($-2.89\%$ uniform versus $-3.23\%$ stretched at $N_r=148$), showing that smaller local oscillations do not translate into higher mean wall-stress accuracy.

The frozen-base eigenvalue modal analysis identifies near-grid-scale azimuthal numerical modes localized within the first two inner-wall fluid cells and maps damped versus growing regions across the $(a,\tau_b)$ parameter plane, showing that lowering $\tau_b$ stabilizes the uniform grid but destabilizes the stretched grid. All six nonlinear simulations align with this stability map: the uniform runs at $(a=0,\tau_b=0.6)$ and stretched hybrid runs at $(a=0.33,\tau_b=1)$ remain bounded through $\hat t=75$, whereas the auxiliary uniform-hybrid runs at $(a=0,\tau_b=1)$ develop inner-wall blow-up despite the active correction. These findings confirm that the hybrid correction enforces viscous stress consistency on stretched grids rather than providing unconditional stability, and that stretching amplitude and bulk relaxation must be chosen jointly using modal screening. Targeted sensitivity checks at $N_r=108$ further show that matching the r148 bulk-to-shear viscosity ratio or evaluating the moving-wall increment at the physical wall surface leaves the global transition histories closely overlapping through $\hat t=33.5$. Together, the results establish both high-order-DNS-level accuracy for uniform body-fitted curvilinear LBM in three-dimensional curved-wall transition and a consistent, spectrally screened framework for smoothly wall-clustered curvilinear lattices.

\section*{CRediT authorship contribution statement}
\textbf{Maher Sawaf:} Conceptualization, Methodology, Software, Validation, Formal analysis, Investigation, Resources, Data curation, Visualization, Writing -- original draft, Writing -- review and editing.

\textbf{Jonas Latt:} Conceptualization, Methodology, Software, Validation, Formal analysis, Investigation, Writing -- review and editing.

\textbf{Nikolaus A. Adams:} Conceptualization, Writing -- review and editing.

\textbf{Mostafa S. Shadloo:} Conceptualization, Supervision, Project administration, Writing -- review and editing.

\section*{Acknowledgements}
The authors acknowledge CRIANN for providing access to computational resources on the Austral supercomputer.

\section*{Data availability}
The numerical data underlying the figures and validation results presented in this work are available from the corresponding author upon reasonable request.

\appendix
\section{Discrete mass balance}\label{app:mass}
The mapping is fixed in time and $\Delta q^i=\Delta t=1$. Let $\bar f_\alpha=\bar N_\alpha/J$. With $R_{000}=\sum_\alpha R_\alpha=0$,
\begin{equation}
\rho=\sum_\alpha\bar f_\alpha=\sum_\alpha f_\alpha,
\qquad M_h=\sum_{\bm q,\alpha}\bar N_\alpha=\sum_{\bm q}J\rho.
\label{eq:mass_definition}
\end{equation}
The mass definition uses $J$ once because the volumetric populations already contain the Jacobian.

\subsection{Collision}
The cumulant update retains the zeroth raw moment, $\sum_\alpha f_\alpha^{\rm post}=\sum_\alpha f_\alpha=\rho$. Relaxation alters only the second and higher moments, and the hybrid shift $C_s$ modifies only a second-moment target. Therefore, at each cell,
\begin{equation}
\sum_\alpha J(f_\alpha^{\rm post}-f_\alpha)=0,
\label{eq:mass_collision}
\end{equation}
independently of the selected shear and bulk relaxation rates.

\subsection{Sources and half-source variables}
The geometric source is prescribed in raw moments with $R_{000}=0$, and reference subtraction preserves this value. The nonequilibrium viscous connection contributes only to first moments, and $R_D$ contributes only to second moments. Hence each source contribution has zero zeroth moment and
\begin{equation}
\sum_\alpha R_\alpha=0,\qquad
\sum_\alpha\bar f_\alpha^*
=\sum_\alpha\bar f_\alpha+\sum_\alpha(f_\alpha^{\rm post}-f_\alpha)+\sum_\alpha R_\alpha
=\rho.
\label{eq:mass_source}
\end{equation}
The four fixed-point source iterations update the recovered velocity and stress without altering this imposed zeroth moment.

\subsection{Reference splitting and streaming}
Set $N_{\alpha,\rm ref}=Jf_{\alpha,\rm ref}$ and $\delta_\alpha^*=J\bar f_\alpha^*-N_{\alpha,\rm ref}$. On interior and periodic links, exact streaming is a permutation of population slots, giving
\begin{equation}
\sum_{\bm q,\alpha}\left[N_{\alpha,\rm ref}(\bm q)+\delta_\alpha^*(\bm q-\bm c_\alpha)\right]
=\sum_{\bm q,\alpha}J\bar f_\alpha^*.
\label{eq:mass_stream}
\end{equation}
Because the same reference state is subtracted prior to streaming and added back afterward within the same time step, constructing it from the instantaneous mean density is a split representation rather than a mass-rescaling step.

\subsection{Cylinder walls}
Pairing each link leaving the fluid with its reflected incoming slot extends the interior streaming permutation to a bijection over all fluid population slots. In the orthogonal annulus, the rest reference is even in velocity ($f_{\alpha,\rm ref}=f_{\bar\alpha,\rm ref}$), so reference replacement introduces zero net mass change.

For a fixed incoming radial sign ($c^r=+1$ at the inner wall or $-1$ at the outer wall), the transverse set spans $c^\theta,c^z\in\{-1,0,1\}$. Because the wall velocity is purely tangential and the metric is diagonal, the tensor-product metric-Gaussian wall equilibrium carries an even zero-mean radial factor, so its odd increment sums to zero over the incoming set $I_w$:
\begin{equation}
\sum_{\alpha\in I_w}J\left[f_\alpha^{\rm eq}(\rho_{\rm ref},\bm U_w)
-f_{\bar\alpha}^{\rm eq}(\rho_{\rm ref},\bm U_w)\right]=0.
\label{eq:mass_wall}
\end{equation}
Summation over $c^\theta,c^z$ yields the same zeroth transverse moment for $\bm U_w$ and $-\bm U_w$, while the radial factors coincide; at the stationary outer wall ($\bm U_w=0$), the increment vanishes identically. Combining Eqs.~\eqref{eq:mass_collision}--\eqref{eq:mass_wall} gives $M_h^{n+1}=M_h^n$ in exact arithmetic for the orthogonal annulus, consistent with the round-off-level deviations in Table~\ref{tab:mass}.

\section{Evaluation point of the moving-wall increment}\label{app:wall_evaluation}
For the orthogonal annulus with purely tangential wall motion, let $M_\alpha=J(f_\alpha^{\rm eq}-f_{\bar\alpha}^{\rm eq})$ denote the moving-wall odd-equilibrium increment in Eq.~\eqref{eq:wall}. The odd tangential factor is proportional to $U_w/h_\theta$, while the incoming radial factor scales as $c_s^2/(2h_r^2)$. Multiplication by $J=h_\theta h_rh_z$ cancels the azimuthal metric $h_\theta$ (and hence the radius dependence). Holding $h_z$, $U_w$, and $\rho_{\rm ref}$ fixed therefore gives $M_\alpha\propto h_r^{-1}$ for each nonzero incoming increment, so evaluating all wall metric factors consistently at the physical wall surface instead of the adjacent fluid cell yields the relative change
\begin{equation}
\frac{M_\alpha^{\rm wall}}{M_\alpha^{\rm cell}}-1
=\frac{h_r^{\rm cell}}{h_r^{\rm wall}}-1
=\frac{a}{1-a}\left[1-\cos\left(\frac{\pi}{N_r}\right)\right].
\label{eq:wall_sensitivity_factor}
\end{equation}
This factor vanishes identically on a uniform radial grid ($a=0$). For $a=0.33$, it equals $2.08368\times10^{-4}$ at $N_r=108$ and $1.10961\times10^{-4}$ at $N_r=148$, explaining why consistent physical-wall evaluation produces closely overlapping transition histories in Fig.~\ref{fig:sensitivity}.

\clearpage
\section{Complete checkpoint values}\label{app:checkpoint_values}
\begin{table}[htbp]
\centering\small
\caption{Complete fixed-time comparison. Reference times and values are specified in Section~\ref{sec:diagnostics}. Signed errors are $100(Q_h/Q_{\rm ref}-1)$.}\label{tab:all_checkpoints}
\begin{tabular}{@{}lrrrrr@{}}
\toprule
Case & $j$ & $\hat E_h$ & $e_E$ (\%) & $\hat\Omega_h$ & $e_\Omega$ (\%)\\
\midrule
$\mathrm{U}_{\mathrm{NC}}^{108}$ & 1 & 0.191819 & -0.031 & 16.58039 & -1.395\\
$\mathrm{U}_{\mathrm{NC}}^{108}$ & 2 & 0.185731 & +0.218 & 14.99860 & -1.906\\
$\mathrm{U}_{\mathrm{NC}}^{108}$ & 3 & 0.174540 & -0.111 & 16.13226 & -3.463\\
$\mathrm{U}_{\mathrm{NC}}^{108}$ & 4 & 0.154343 & -0.444 & 13.22719 & -3.126\\
$\mathrm{U}_{\mathrm{NC}}^{148}$ & 1 & 0.191940 & +0.033 & 16.76943 & -0.271\\
$\mathrm{U}_{\mathrm{NC}}^{148}$ & 2 & 0.185801 & +0.256 & 15.28444 & -0.036\\
$\mathrm{U}_{\mathrm{NC}}^{148}$ & 3 & 0.174583 & -0.086 & 16.65447 & -0.338\\
$\mathrm{U}_{\mathrm{NC}}^{148}$ & 4 & 0.154737 & -0.190 & 13.44660 & -1.519\\
$\mathrm{S}_{\mathrm{H}}^{108}$ & 1 & 0.191694 & -0.096 & 16.46631 & -2.074\\
$\mathrm{S}_{\mathrm{H}}^{108}$ & 2 & 0.185559 & +0.126 & 14.76330 & -3.445\\
$\mathrm{S}_{\mathrm{H}}^{108}$ & 3 & 0.174614 & -0.069 & 15.86133 & -5.084\\
$\mathrm{S}_{\mathrm{H}}^{108}$ & 4 & 0.154367 & -0.428 & 13.24416 & -3.002\\
$\mathrm{S}_{\mathrm{H}}^{148}$ & 1 & 0.191790 & -0.046 & 16.66947 & -0.865\\
$\mathrm{S}_{\mathrm{H}}^{148}$ & 2 & 0.185635 & +0.166 & 15.05634 & -1.528\\
$\mathrm{S}_{\mathrm{H}}^{148}$ & 3 & 0.174600 & -0.077 & 16.36747 & -2.056\\
$\mathrm{S}_{\mathrm{H}}^{148}$ & 4 & 0.154441 & -0.380 & 13.48387 & -1.246\\
$\mathrm{U}_{\mathrm{H}}^{108}$ & 1 & 0.191691 & -0.097 & 16.53703 & -1.653\\
$\mathrm{U}_{\mathrm{H}}^{108}$ & 2 & 0.185531 & +0.111 & 14.89918 & -2.556\\
$\mathrm{U}_{\mathrm{H}}^{108}$ & 3 & 0.174450 & -0.163 & 16.03622 & -4.038\\
$\mathrm{U}_{\mathrm{H}}^{108}$ & 4 & 0.154414 & -0.398 & 13.13595 & -3.794\\
$\mathrm{U}_{\mathrm{H}}^{148}$ & 1 & 0.191774 & -0.054 & 16.68336 & -0.783\\
$\mathrm{U}_{\mathrm{H}}^{148}$ & 2 & 0.185615 & +0.156 & 15.11456 & -1.147\\
$\mathrm{U}_{\mathrm{H}}^{148}$ & 3 & 0.174509 & -0.129 & 16.48405 & -1.358\\
$\mathrm{U}_{\mathrm{H}}^{148}$ & 4 & 0.154487 & -0.351 & 13.52567 & -0.940\\
\bottomrule
\end{tabular}
\end{table}

\end{document}